\PassOptionsToPackage{hyperfootnotes=false,hypertexnames=false}{hyperref}
\documentclass[a4paper,fleqn]{cas-dc}

\usepackage[numbers,sort&compress]{natbib}
\usepackage{microtype}
\usepackage[T1]{fontenc}
\usepackage{amsmath,amssymb,amsthm}
\usepackage{graphicx}
\usepackage{booktabs}
\usepackage{multirow}
\usepackage{adjustbox}
\usepackage{xcolor}
\usepackage{colortbl}
\usepackage{algorithm}
\usepackage[noend]{algpseudocode}
\usepackage{tcolorbox}
\usepackage{tikz}
\usetikzlibrary{arrows.meta,positioning}
\usepackage{xspace}
\usepackage{enumitem}
\usepackage{url}
\usepackage{orcidlink}
\newsavebox{\figfitbox}
\newif\iffigfitexact
\figfitexactfalse
\makeatletter
\newenvironment{figfit}[1]{\def\figfit@width{#1}\begin{lrbox}{\figfitbox}\figfitfont}{%
  \end{lrbox}%
  \ifdim\wd\figfitbox>\figfit@width\relax\figfitexacttrue\fi
  \iffigfitexact
    \resizebox{\figfit@width}{!}{\usebox{\figfitbox}}%
  \else
    \usebox{\figfitbox}%
  \fi}
\makeatother
\usetikzlibrary{positioning,arrows.meta,calc,fit,backgrounds}
\definecolor{figdrain}{HTML}{D55E00}
\definecolor{figpl}{HTML}{0072B2}
\definecolor{figvar}{HTML}{E69F00}
\definecolor{fignfill}{HTML}{E8E8E8}
\definecolor{fignline}{HTML}{555555}
\colorlet{figvartext}{figvar!75!black}
\colorlet{figvarfill}{figvar!20}
\colorlet{figvardraw}{figvar!85!black}
\newcommand{\figtt}{\fontencoding{T1}\fontfamily{zi4}\selectfont}
\newcommand{\figtok}[1]{{\figtt #1}}
\newcommand{\figvar}[1]{\textcolor{figvartext}{#1}}
\newcommand{\figwc}{\figtok{<*>}}
\newcommand{\figttell}{\hbox to 0.5em{\hss\hbox to 0pt{\hss.\hss}\kern0.17em
  \hbox to 0pt{\hss.\hss}\kern0.17em\hbox to 0pt{\hss.\hss}\hss}}
\newcommand{\figell}{\mbox{.\kern.08em.\kern.08em.}}
\newcommand{\figcdots}{\mkern1mu{\cdotp}\mkern-1mu{\cdotp}\mkern-1mu{\cdotp}\mkern1mu}
\newcommand{\figvdots}{\vbox{\baselineskip2.1pt\lineskiplimit-10pt\hbox{.}\hbox{.}\hbox{.}}}
\newcommand{\figcnum}[2][fignline]{\tikz[baseline=(c.base)]\node[circle,fill=#1,text=white,
  inner sep=0pt,minimum size=9.5pt,font=\fontsize{7}{7}\selectfont\bfseries](c){#2};}
\makeatletter
\newcommand{\fig@mathsize}[1]{\expandafter\def\csname S@#1\endcsname
  {\gdef\tf@size{#1}\gdef\sf@size{6.5}\gdef\ssf@size{6.5}}}
\newcommand{\figsetup}{%
  \thickmuskip=4mu plus 1mu minus 1mu
  \medmuskip=3mu plus 1mu minus 1mu
  \fig@mathsize{7}\fig@mathsize{7.2}\fig@mathsize{7.5}\fig@mathsize{8}%
  \gdef\glb@currsize{}}%
\newcommand{\figcleanup}{\gdef\glb@currsize{}}%
\makeatother
\newcount\figpicdepth
\tikzset{figpicture/.style={
  execute at begin picture={\advance\figpicdepth by 1
    \ifnum\figpicdepth=1 \figsetup\fi},
  execute at end picture={\ifnum\figpicdepth=1 \figcleanup
    \path ([shift={(-2pt,-2pt)}]current bounding box.south west)
          ([shift={(2pt,2pt)}]current bounding box.north east);\fi}}}
\usepackage{pgfplots}
\pgfplotsset{compat=1.18}
\usepgfplotslibrary{groupplots,fillbetween}
\usetikzlibrary{calc,patterns.meta}
\definecolor{figDrain}{HTML}{D55E00}
\definecolor{figPL}{HTML}{0072B2}
\definecolor{figAnchor}{HTML}{009E73}
\definecolor{figBase}{HTML}{CC79A7}
\definecolor{figGrey}{HTML}{555555}
\definecolor{figNeutral}{HTML}{A6A6A6}
\definecolor{figBand}{HTML}{E6E6E6}
\definecolor{figGrid}{HTML}{DDDDDD}
\definecolor{figNoiseCell}{HTML}{F2F2F2}
\pgfdeclareplotmark{figstop}{%
  \pgfpathmoveto{\pgfqpoint{-0.5\pgfplotmarksize}{-1\pgfplotmarksize}}%
  \pgfpathlineto{\pgfqpoint{0pt}{-0.5\pgfplotmarksize}}%
  \pgfpathlineto{\pgfqpoint{0.5\pgfplotmarksize}{-1\pgfplotmarksize}}%
  \pgfpathlineto{\pgfqpoint{1\pgfplotmarksize}{-0.5\pgfplotmarksize}}%
  \pgfpathlineto{\pgfqpoint{0.5\pgfplotmarksize}{0pt}}%
  \pgfpathlineto{\pgfqpoint{1\pgfplotmarksize}{0.5\pgfplotmarksize}}%
  \pgfpathlineto{\pgfqpoint{0.5\pgfplotmarksize}{1\pgfplotmarksize}}%
  \pgfpathlineto{\pgfqpoint{0pt}{0.5\pgfplotmarksize}}%
  \pgfpathlineto{\pgfqpoint{-0.5\pgfplotmarksize}{1\pgfplotmarksize}}%
  \pgfpathlineto{\pgfqpoint{-1\pgfplotmarksize}{0.5\pgfplotmarksize}}%
  \pgfpathlineto{\pgfqpoint{-0.5\pgfplotmarksize}{0pt}}%
  \pgfpathlineto{\pgfqpoint{-1\pgfplotmarksize}{-0.5\pgfplotmarksize}}%
  \pgfpathclose\pgfusepathqfillstroke}
\pgfplotsset{
  fig axis/.style={
    scale only axis,
    axis line style={line width=0.6bp},
    tick align=outside, tick pos=left,
    major tick length=2.5bp, minor tick length=1.5bp,
    every tick/.style={black, line width=0.6bp},
    minor tick style={black, line width=0.4bp},
    tick label style={font=\scriptsize},
    xticklabel style={inner xsep=0pt, inner ysep=2bp},
    yticklabel style={inner xsep=2bp, inner ysep=0pt},
    label style={font=\footnotesize},
    xlabel style={inner sep=0pt, yshift=-2bp},
    ylabel style={inner sep=0pt, yshift=2bp},
    grid=major, major grid style={line width=0.4bp, figGrid},
    legend style={font=\scriptsize, draw=none, fill=none, inner sep=0pt,
      column sep=0pt, row sep=1.5pt, nodes={inner sep=1.2pt},
      /tikz/every even column/.append style={column sep=7pt}},
    legend cell align=left,
    legend image code/.code={%
      \path (0bp,0bp) (\pgfkeysvalueof{/tikz/fig handle},0bp);%
      \draw[mark repeat=2, mark phase=2, #1] plot coordinates
        {(0bp,0bp) (\pgfkeysvalueof{/tikz/fig handle mid},0bp) (\pgfkeysvalueof{/tikz/fig handle},0bp)};},
  },
  fig drain/.style={figDrain, line width=1.1bp, dash pattern=on 4.4bp off 1.76bp,
    mark=square*, mark size=1.5bp, mark options={solid, draw=none, line width=0pt, fill=figDrain}},
  fig pl/.style={figPL, line width=1.1bp, solid,
    mark=*, mark size=1.5bp, mark options={solid, draw=none, line width=0pt, fill=figPL}},
  fig anchor/.style={figAnchor, line width=1.1bp, dash pattern=on 5.5bp off 1.54bp on 1.32bp off 1.54bp,
    mark=triangle*, mark size=2.0bp, mark options={solid, draw=none, line width=0pt, fill=figAnchor}},
  fig base/.style={figBase, line width=1.1bp, dash pattern=on 1.32bp off 1.32bp,
    mark=diamond*, mark size=2.0bp, mark options={solid, draw=none, line width=0pt, fill=figBase}},
  fig stop/.style={only marks, forget plot, mark=figstop, mark size=3bp,
    mark options={solid, fill=#1, draw=white, line width=0.5bp}},
  fig stop legend/.style={only marks, mark=figstop, mark size=2.5bp,
    mark options={solid, fill=figGrey, draw=white, line width=0.5bp},
    legend image code/.code={%
      \path (0bp,0bp) (\pgfkeysvalueof{/tikz/fig handle},0bp);
      \draw[#1] plot coordinates {(\pgfkeysvalueof{/tikz/fig handle mid},0bp)};}},
  fig patch/.style={draw=none, legend image code/.code={%
    \path[#1] (0bp,-0.15em) rectangle (\pgfkeysvalueof{/tikz/fig handle},0.6em);
    \path (0bp,0bp) (\pgfkeysvalueof{/tikz/fig handle}+\pgfkeysvalueof{/tikz/fig textpad},0bp);}},
}
\tikzset{
  fig handle/.initial=18.2bp, fig handle mid/.initial=9.1bp, fig textpad/.initial=1.6bp,
  fig budget/.style={figGrey, line width=0.6bp, dash pattern=on 0.6bp off 0.99bp},
  fig note/.style={inner sep=0pt, font=\scriptsize},
  fig notes/.style={fig note, align=#1, execute at begin node={\setlength{\baselineskip}{7.0bp}}},
  fig notes/.default=center,
  fig hatch/.style={draw=none, pattern={Lines[angle=45, distance=3.2bp, line width=1bp]}, pattern color=#1},
  fig hatched bar/.style={fill=figDrain, postaction={fig hatch=white}},
}

\newtheorem{theorem}{Theorem}

\theoremstyle{definition}

\def\tool{\textup{\textrm{\textsc{PL}}}\xspace}

\newcommand{\figfitfont}{\normalfont\normalsize}
\makeatletter
\DeclareFontFamily{T1}{figzi4}{\hyphenchar\font=\m@ne}
\DeclareFontShape{T1}{figzi4}{m}{n}{<-> t1-zi4r-0}{}
\DeclareFontShape{T1}{figzi4}{b}{n}{<-> t1-zi4b-0}{}
\DeclareFontShape{T1}{figzi4}{bx}{n}{<-> ssub * figzi4/b/n}{}
\DeclareFontShape{T1}{figzi4}{m}{it}{<-> ssub * figzi4/m/n}{}
\DeclareFontShape{T1}{figzi4}{b}{it}{<-> ssub * figzi4/b/n}{}
\makeatother
\renewcommand{\figtt}{\fontencoding{T1}\fontfamily{figzi4}\selectfont}

\newcommand{\anExDrainGroups}{1}
\newcommand{\anExGroups}{50}
\newcommand{\anExMismatch}{19,600}
\newcommand{\anExN}{20,000}

\newcommand{\anHdfsAnchorLines}{103,000}
\newcommand{\anHdfsAnchorSec}{120.2}
\newcommand{\anHdfsAnchorSlope}{2.32}

\newcommand{\anHdfsPlLines}{200,000}
\newcommand{\anHdfsPlSec}{1.1}
\newcommand{\anHdfsSt}{0.9}

\newcommand{\anMixedAnchorSec}{1.3}

\newcommand{\anMixedPlSec}{1.0}
\newcommand{\anMixedSt}{0.7}
\newcommand{\anN}{200,000}
\newcommand{\anRepeats}{3}
\newcommand{\anSpreadMax}{32}
\newcommand{\bndCases}{10}
\newcommand{\bndRuns}{20}
\newcommand{\diffConfigs}{4,800}
\newcommand{\diffDecisionsM}{3.7}
\newcommand{\diffFilterM}{2.2}
\newcommand{\diffMismatch}{0}
\newcommand{\hwCpu}{Intel Core Ultra 7 366H}
\newcommand{\hwCpus}{16}
\newcommand{\hwKernel}{6.18.33.2}
\newcommand{\hwPy}{3.12.16}
\newcommand{\hwRam}{11.7}
\newcommand{\lpBestSpeedup}{2.13}
\newcommand{\lpBestSys}{OpenStack}
\newcommand{\lpCiEqual}{4}
\newcommand{\lpCiFaster}{5}
\newcommand{\lpCiSlower}{5}

\newcommand{\lpMacSpeedup}{1.43}

\newcommand{\lpOpenStackLeaf}{3,933}
\newcommand{\lpOpenStackPg}{5.6}
\newcommand{\lpOpenStackRef}{11.9}

\newcommand{\lpPasses}{10}
\newcommand{\lpThunderbirdLeaf}{6,186}
\newcommand{\lpThunderbirdPg}{92.6}
\newcommand{\lpThunderbirdRef}{187.0}
\newcommand{\lpThunderbirdSavedPct}{97}
\newcommand{\lpThunderbirdSpeedup}{2.02}
\newcommand{\lpTotalPg}{209.8}
\newcommand{\lpTotalRef}{307.5}
\newcommand{\lpTotalSpeedup}{1.47}
\newcommand{\lpWorstCiHi}{0.99}
\newcommand{\lpWorstCiLo}{0.87}
\newcommand{\lpWorstOverheadPct}{7}
\newcommand{\lpWorstSpeedup}{0.94}

\newcommand{\lpWorstSys}{HPC}
\newcommand{\maxLogsM}{16.6}
\newcommand{\meanFGA}{0.554}
\newcommand{\meanFTA}{0.282}
\newcommand{\meanGA}{0.843}
\newcommand{\meanPA}{0.468}
\newcommand{\memHDFS}{0.71}
\newcommand{\memMaxDiff}{0.07}
\newcommand{\memSpark}{0.49}
\newcommand{\nLogsTotal}{50,416,623}
\newcommand{\nSys}{14}
\newcommand{\offDrainCells}{56}
\newcommand{\offDrainMaxDiff}{0.001}
\newcommand{\pathFilterPct}{4.6}
\newcommand{\pathFullPct}{0.01}
\newcommand{\pathSmallPct}{95.4}

\newcommand{\qAELGA}{0.856}
\newcommand{\qAELPA}{0.444}

\newcommand{\qBrainGA}{0.819}
\newcommand{\qBrainPA}{0.398}

\newcommand{\qDrainMaxCellDiff}{0.165}
\newcommand{\qDrainMaxDiff}{0.013}

\newcommand{\qLUNARFTA}{0.703}

\newcommand{\qLUNARPA}{0.830}

\newcommand{\qLogBatcherFTA}{0.722}

\newcommand{\qLogBatcherPA}{0.786}
\newcommand{\scDrainFitHi}{26,000}
\newcommand{\scDrainFitLo}{2,828}
\newcommand{\scPgFitHi}{500,000}
\newcommand{\scPgFitLo}{64,000}
\newcommand{\scalN}{500,000}
\newcommand{\scalRepText}{; over 4 runs and fit windows of the last factor of 5 to 20, the slopes ranged from 1.99 to 2.04 for Drain and from 0.97 to 1.11 for \tool{}}
\newcommand{\selAllIdentical}{all}
\newcommand{\selN}{6,000}
\newcommand{\selPgN}{200,000}
\newcommand{\selSlopeMax}{2.2}
\newcommand{\selSlopeMin}{1.9}
\newcommand{\selSlopeUnique}{1.01}
\newcommand{\selSpeedEight}{2.4}
\newcommand{\selSpeedFourK}{212}
\newcommand{\selSpeedSixteen}{4.5}
\newcommand{\selSpeedSixtyFour}{15}
\newcommand{\selWorkSixteen}{22}

\newcommand{\sensLowGamma}{7.44}
\newcommand{\sensMax}{1.82}
\newcommand{\sensMin}{1.62}
\newcommand{\sensN}{16}

\newcommand{\slopeCfRef}{2.02}
\newcommand{\slopeDrainPg}{0.98}
\newcommand{\slopeDrainRef}{2.02}
\newcommand{\slopeFitPts}{7}
\newcommand{\slopeRtwoMin}{0.996}
\newcommand{\stBGLDrainPct}{18}

\newcommand{\stBGLLeafMax}{65,536}

\newcommand{\stBGLPgSec}{19.2}
\newcommand{\stHDFSDrainPct}{14}

\newcommand{\stHDFSEmptyPct}{4.5}
\newcommand{\stHDFSFilterPct}{68}

\newcommand{\stHDFSLeafMax}{466,647}
\newcommand{\stHDFSLeafMaxPrev}{466,646}

\newcommand{\stHDFSPgSec}{129.1}
\newcommand{\stSparkDrainPct}{10}

\newcommand{\stSparkEmptyPct}{2.7}
\newcommand{\stSparkFilterPct}{51}
\newcommand{\stSparkFullPct}{0.08}
\newcommand{\stSparkLeafMax}{412,108}

\newcommand{\stSparkPgSec}{329.4}
\newcommand{\swAllIdentical}{all}
\newcommand{\swCount}{9}
\newcommand{\swDrainMaxLines}{20,000}
\newcommand{\swDrainSpreadMax}{3}
\newcommand{\swLoMaxRatio}{0.92}
\newcommand{\swLoMinRatio}{0.87}
\newcommand{\swN}{50,000}
\newcommand{\swPlMaxSec}{0.45}

\begin{document}
\let\WriteBookmarks\relax
\def\floatpagepagefraction{1}
\def\textpagefraction{.001}

\shorttitle{Pigeonhole Leaves: Exact Acceleration of Drain}
\shortauthors{S.R.K. Kottapalli et~al.}

\title [mode = title]{Pigeonhole Leaves: Exact Acceleration of Drain for Online Log Parsing}

\author[1]{Siva Rama Krishna Kottapalli}[orcid=0009-0003-3353-6127]
\credit{Conceptualization, Methodology, Software, Validation, Formal analysis, Investigation,
Resources, Data curation, Writing -- original draft, Writing -- review \& editing, Visualization,
Project administration}
\affiliation[1]{organization={Independent Researcher}, city={Dracut}, state={MA}, country={USA}}

\author[2]{Ramesh Doddaiah}[orcid=0000-0003-2057-2383]
\cormark[1]
\ead{rdoddaiah@wpi.edu}
\credit{Writing -- review \& editing, Validation}
\affiliation[2]{organization={Worcester Polytechnic Institute}, addressline={100 Institute Road}, city={Worcester}, state={MA}, postcode={01609}, country={USA}}

\author[3]{Karthik Hubli}[orcid=0009-0003-1332-5859]
\credit{Writing -- review \& editing, Validation}
\affiliation[3]{organization={Independent Researcher}, city={Northborough}, state={MA}, country={USA}}

\cortext[cor1]{Corresponding author}

\begin{abstract}
Log parsing is the first step of automated log analysis, so an online parser must keep pace with the
stream. Drain, the baseline of major
log-parsing benchmarks, routes each message to a leaf of a fixed-depth tree and compares it with
every log group in that leaf, assuming leaves stay small. When masks miss an identifier
such as a block id, every new value opens a group in the same leaf, and
parsing cost becomes quadratic. On real logs a single leaf reaches \stHDFSLeafMax{}
groups, and Drain does not finish HDFS and Spark within ten minutes. We present \tool{} (Pigeonhole
Leaves), a drop-in replacement for the leaf comparison of the reference Drain implementation. A
message can join a group only if the two share enough tokens, so by the pigeonhole principle a
qualifying group must contain one of the message's rarest tokens. \tool{} indexes each leaf's tokens
and compares the message only with groups sharing such a token. We prove, and confirm in
\diffConfigs{} randomized configurations, that \tool{} returns exactly the reference Drain's group
for every non-empty message. On the \nSys{} Loghub-2.0 systems, \tool{} keeps Drain's accuracy unchanged, is at
most \lpWorstOverheadPct\,\% slower in median when leaves stay small, and is up to \lpBestSpeedup$\times$
faster where a leaf grows. It parses HDFS and Spark in \stHDFSPgSec\,s and \stSparkPgSec\,s, and on a
synthetic stream where every message carries a fresh identifier it lowers the growth of parsing time from quadratic (log-log
slope \slopeDrainRef) to near-linear (\slopeDrainPg).
\end{abstract}

\begin{keywords}
log parsing \sep Drain \sep online clustering \sep count filtering \sep candidate filtering \sep scalability
\end{keywords}

\expandafter\wd\csname g^^5fstm^^5fkey^^5fbox\endcsname=0pt
\maketitle

\section{Introduction}
\label{sec:intro}

Modern software systems operate at an unprecedented scale. Large online services such as search
engines and cloud platforms serve millions of users around the
clock~\cite{he2018identifying,he2021survey}, and LLM-based agents now plan, call tools and act
autonomously~\cite{dong2024agentops}. All of these systems record their runtime behavior in logs,
and together they produce far more logs than any engineer can read~\cite{he2021survey}.

\begin{figure}[pos=t]
\centering
\begin{figfit}{\columnwidth}%
\begin{tikzpicture}[figpicture,
  >={Stealth[length=4.2pt,width=3.6pt]},
  font=\fontsize{7.5}{9}\selectfont,
  lbl/.style={font=\fontsize{7.5}{9}\selectfont\bfseries,text=fignline,anchor=west,inner sep=0pt},
  chip/.style={draw=fignline!70,fill=fignfill,rounded corners=1.5pt,line width=0.5pt,
    font=\fontsize{7}{8}\selectfont\figtt,inner xsep=1.5pt,inner ysep=1.6pt,
    text height=5.2pt,text depth=1.4pt,anchor=west},
  vchip/.style={chip,draw=figvardraw,fill=figvarfill,text=figvartext},
  hchip/.style={chip,draw=fignline!60,fill=white,text=fignline},
  key/.style={font=\fontsize{6.5}{7}\selectfont\itshape,text=fignline,anchor=base,inner sep=0pt},
  flow/.style={->,line width=0.7pt,draw=fignline},
  note/.style={font=\fontsize{7}{8}\selectfont\itshape,text=fignline,anchor=west,inner sep=0pt},
  panel/.style={draw=none,fill=fignfill!45,rounded corners=3pt},
]
\def\gx{0.055}
\def\xo{1.42}
\node[lbl] at (0,0) (lraw) {Raw log};
\node[draw=fignline,fill=white,rounded corners=3pt,line width=0.6pt,anchor=north west,align=left,
  inner sep=3.5pt,font=\fontsize{7}{8.8}\selectfont\figtt] (raw) at (\xo,0.17)
  {\textcolor{fignline}{081111 080605 23748 INFO dfs.DataNode\$PacketResponder:}\\
   Received block \figvar{blk\_6010970853707189623}\\
   of size \figvar{67108864} from \figvar{/10.250.7.230}};

\def\yh{-1.9}
\node[lbl] at (0,\yh) {Header};
\node[hchip] (h1) at (\xo,\yh) {081111};
\node[hchip,right=\gx of h1] (h2) {080605};
\node[hchip,right=\gx of h2] (h3) {23748};
\node[hchip,right=\gx of h3] (h4) {INFO};
\node[hchip,right=\gx of h4] (h5) {dfs.DataNode\$PacketResponder};
\foreach \n/\k in {h1/date,h2/time,h3/pid,h4/level,h5/component} \node[key] (k\n) at ($(\n.north)+(0,0.1)$) {\k};
\def\yc{-2.45}
\node[lbl] at (0,\yc) {Content};
\node[chip] (c1) at (\xo,\yc) {Received};
\node[chip,right=\gx of c1] (c2) {block};
\node[vchip,right=\gx of c2] (c3) {blk\_6010970853707189623};
\node[chip,below=0.12 of c1.south west,anchor=north west] (c4) {of};
\node[chip,right=\gx of c4] (c5) {size};
\node[vchip,right=\gx of c5] (c6) {67108864};
\node[chip,right=\gx of c6] (c7) {from};
\node[vchip,right=\gx of c7] (c8) {/10.250.7.230};

\def\yt{-3.95}
\node[lbl] at (0,\yt) {Template};
\node[chip] (t1) at (\xo,\yt) {Received};
\node[chip,right=\gx of t1] (t2) {block};
\node[vchip,right=\gx of t2] (t3) {<*>};
\node[chip,right=\gx of t3] (t4) {of};
\node[chip,right=\gx of t4] (t5) {size};
\node[vchip,right=\gx of t5] (t6) {<*>};
\node[chip,right=\gx of t6] (t7) {from};
\node[vchip,right=\gx of t7] (t8) {<*>};

\def\yp{-4.47}
\node[lbl] at (0,\yp) {Parameters};
\node[vchip] (q1) at (\xo,\yp) {blk\_6010970853707189623};
\node[vchip,right=\gx of q1] (q2) {67108864};
\node[vchip,right=\gx of q2] (q3) {/10.250.7.230};
\def\yl{-5.02}
\node[chip,minimum width=0.32cm] (lg1) at (\xo,\yl) {};
\node[note,font=\fontsize{7}{8}\selectfont] (lt1) at ($(lg1.east)+(0.08,0)$) {constant};
\node[vchip,minimum width=0.32cm] (lg2) at ($(lt1.east)+(0.3,0)$) {};
\node[note,font=\fontsize{7}{8}\selectfont] (lt2) at ($(lg2.east)+(0.08,0)$) {variable};
\node[hchip,minimum width=0.32cm] (lg3) at ($(lt2.east)+(0.3,0)$) {};
\node[note,font=\fontsize{7}{8}\selectfont] (lt3) at ($(lg3.east)+(0.08,0)$) {header field};
\begin{scope}[on background layer]
\node[panel,inner sep=3pt,fit={(0,\yh) (h5.east) (kh5.north) (c8.south)}] (P1) {};
\node[panel,inner sep=3pt,fit={(0,\yt) (t1.north) (q3.south) (P1.east |- t1.east)}] (P2) {};
\end{scope}
\draw[flow] (raw.south -| h1.center) -- (P1.north -| h1.center);
\node[note] at ($(raw.south -| h1.center)!0.5!(P1.north -| h1.center)+(0.15,0)$) {split by the HDFS log format};
\draw[flow] (P1.south -| h1.center) -- (P2.north -| h1.center);
\node[note] at ($(P1.south -| h1.center)!0.5!(P2.north -| h1.center)+(0.15,0)$) {log parsing: template of event \textbf{E41}};
\end{tikzpicture}
\end{figfit}%

\caption{Log parsing on a real HDFS log line. The header is split off with the log format, and the
parser separates the constant template (event E41 in Loghub-2.0) from the variable parameters.}
\label{fig:parse}
\end{figure}
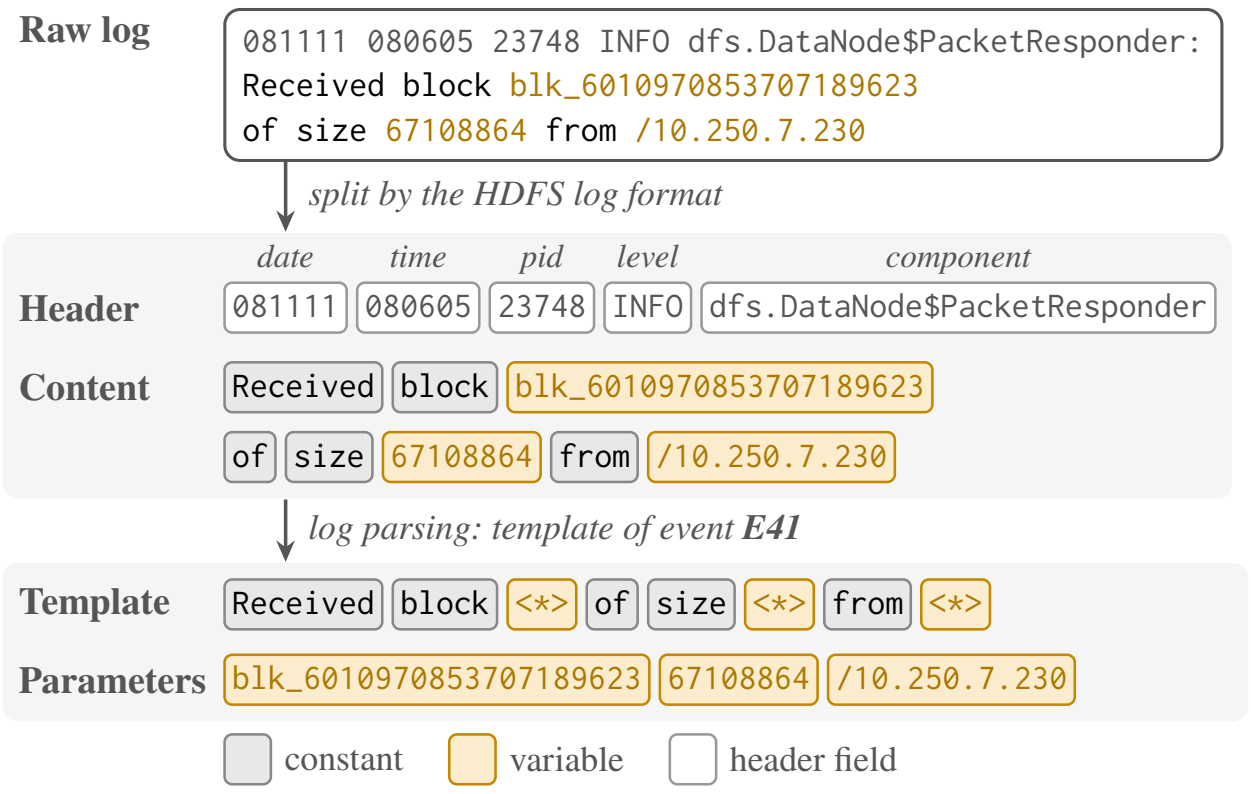

Logs are often the only record of how a system actually behaved, and they carry rich information
about its state. Automated log analysis turns this information into action. It detects recurring
problem patterns~\cite{xu2009largescale,he2018identifying}, flags
anomalies~\cite{du2017deeplog,he2016experience,zhang2019robust}, and localizes faults and their
root causes~\cite{amar2019mining}. Manual inspection is impractical at this
scale~\cite{he2021survey}, and these techniques cannot work on free text directly, because they first need
every message turned into a structured event. This step is called \emph{log parsing}. Each message
is split into a constant \emph{template}, which identifies the event, and variable
\emph{parameters}, such as block ids, sizes and addresses (Fig.~\ref{fig:parse}). Templates could in
principle be read off the logging statements in the source code, but the source code is often
unavailable, for example for third-party components and black-box
services~\cite{zhu2019benchmarks,he2021survey}, so parsers must infer the templates from the logs
themselves. Because parsing is the first step of the pipeline, it must be accurate and it must keep
pace with the incoming stream.

Existing log parsers fall into three families. \textbf{Syntax-based parsers} such as
Drain~\cite{he2017drain}, AEL~\cite{jiang2008abstracting} and Brain~\cite{yu2023brain} use
frequencies, clustering or hand-designed heuristics. They need no training and are fast. Drain routes each message through a fixed-depth tree to a small group
of candidate templates and compares the message only with those, which makes it online and cheap.
The major benchmarks evaluate it~\cite{zhu2019benchmarks,jiang2024loghub2}, and recent parsers report their results against it~\cite{jiang2024lilac,huang2025no,shan2026celerlog}.
\textbf{Semantic-based parsers} such as UniParser~\cite{liu2022uniparser} and
LogPPT~\cite{le2023logppt} train neural models to label tokens as constants or variables.
\textbf{LLM-based parsers} such as LILAC~\cite{jiang2024lilac}, LogBatcher~\cite{xiao2024free},
LUNAR~\cite{huang2025no}, VarParser~\cite{varparser2026} and CelerLog~\cite{shan2026celerlog} ask a
large language model for the template and reach the highest accuracy, but each model call is
expensive, so they first group or cache messages and invoke the model only for new patterns. Fast
grouping therefore matters in every family.

Among all these parsers, Drain holds a special place. It is the common reference point when new parsers are evaluated~\cite{zhu2019benchmarks,jiang2024loghub2,shan2026celerlog}, and its streaming version Drain3 runs in production log
pipelines~\cite{drain3}. A weakness in Drain therefore affects both how new methods are judged and
how real systems are monitored, and Drain has one. Its speed depends on every leaf of its tree
holding only a few templates, and the leaves stay small only thanks to its masking step. Before a
message is routed, regular expressions replace values that change from line to line, such as IP
addresses or block ids, with \texttt{<*>}, so that all lines of the same event look alike and share
one group. If variable or masked values leave a message with too few tokens that can match any
existing group, it opens a new group, and such groups can accumulate in the \emph{same} leaf. On Loghub-2.0 a single HDFS leaf grows to \stHDFSLeafMax{} groups and a single Spark leaf to
\stSparkLeafMax{}. Each new message is then compared with all of them, the cost becomes quadratic in
the length of the log, and Drain does not finish these logs within its time budget. Because log parsing runs continuously, this wasted comparison work costs CPU time for as long as the system runs. The usual
remedies, such as evicting old groups or sampling candidates, change which group a message
joins, so the result is no longer Drain's result.

We present \tool{} (\emph{Pigeonhole Leaves}), a drop-in replacement for the leaf comparison of the reference
Drain implementation that is fast \emph{and} returns exactly the same group as Drain for every non-empty message. The idea is a
simple counting argument. A message can join a group only if the two agree on at least $T$ of the
message's tokens. If a group agrees on that many tokens, it must agree on at least one of the
message's rarest tokens. \tool{} therefore keeps a small index from tokens to groups and checks
only the groups that share one of those rare tokens. For a message with a fresh identifier this
set can be empty, and the decision is then made without scanning the leaf at all.

The main contributions of this work are:
\begin{itemize}[leftmargin=*]
\item We show how and why Drain's per-leaf comparison becomes quadratic when masking misses an
identifier, a failure mode that per-system tuning hides but generic deployments expose.
\item We propose \tool{}, a pigeonhole-based candidate filter that replaces only Drain's leaf
comparison and provably returns the same group, including Drain's tie-breaking rules, for the reference
implementation and any Drain variant with the four properties of \S\ref{sec:correct}.
\item We evaluate \tool{} on the \nSys{} Loghub-2.0 systems with the standard metrics. \tool{} keeps
Drain's accuracy exactly (GA \meanGA, PA \meanPA, FGA \meanFGA, FTA \meanFTA), is at most
\lpWorstOverheadPct\,\% slower in median on systems whose leaves stay small, and is up to \lpBestSpeedup$\times$ faster where a leaf
grows.
\item We show that \tool{} removes Drain's quadratic growth when identifiers are new. It parses HDFS and Spark, which
Drain does not finish within ten minutes, in \stHDFSPgSec\,s and \stSparkPgSec\,s, and on a stream of unique identifiers
it lowers the growth of parsing time from quadratic (log-log slope \slopeDrainRef) to near-linear
(\slopeDrainPg). When the identifier values repeat, \tool{} stays faster by a constant factor but
grows quadratically like Drain (\S\ref{sec:rq3}). Its output matched Drain in all \diffConfigs{} randomized test configurations.
\end{itemize}

\section{Background and Related Work}
\label{sec:background}

\subsection{Log Parsing}
Log parsing is the first step of automated log analysis~\cite{he2021survey,zhu2019benchmarks}. A raw
log line has two parts. The \emph{header} (timestamp, process id, level, component) follows a fixed
format and is extracted with a per-system format string. The \emph{content} is free text written by
a developer's logging statement, and it is what a parser works on. The parser separates the content
into a constant template, in which every variable position is replaced by the placeholder
\texttt{<*>}, and the variable parameters (Fig.~\ref{fig:parse}).

If the source code were available, templates could be read off the logging statements directly.
In practice the code of third-party libraries, closed-source services and legacy components is
often missing, and logging statements change with every release~\cite{he2021survey}. Parsers
therefore learn templates from the logs alone. They work in one of two modes. An \emph{offline}
parser sees the whole log before it decides, while an \emph{online} parser handles one message at a
time as it arrives and updates its templates as it goes. Online parsing is what monitoring and
alerting need, because the structured events must be available as soon as the logs are written.
Parsers are judged by how well their grouping and their template text agree with a manually
labeled ground truth (\S\ref{sec:eval}), and, in practice, by how fast they keep up with the stream.

\subsection{Syntax-based Log Parsers}
Syntax-based parsers rely on the observation that constant tokens recur across many messages while
variable tokens change. They differ in how they find the recurring part.
\emph{Frequency-based} parsers such as SLCT~\cite{vaarandi2003slct} and
LogCluster~\cite{vaarandi2015logcluster} count how often each token appears at each position and
turn frequent combinations into patterns. \emph{Clustering-based} parsers such as
LKE~\cite{fu2009lke} and LogMine~\cite{hamooni2016logmine} measure the distance between messages,
group similar ones, and derive one template per group. \emph{Heuristic} parsers encode domain rules.
AEL~\cite{jiang2008abstracting} and IPLoM~\cite{makanju2009iplom} partition messages by length and
token positions, Spell~\cite{du2016spell} matches messages by their longest common subsequence,
Drain~\cite{he2017drain} routes them through a fixed-depth tree, and Brain~\cite{yu2023brain}
builds templates from the longest common pattern found with a bidirectional tree.

These parsers need no labeled data, run on a CPU, and are the fastest
family~\cite{zhu2019benchmarks,jiang2024loghub2}. Their weakness is that they see only surface
syntax. They depend on hand-written masks and on thresholds that must be tuned per system, and they
make mistakes when a variable looks like a constant or the other way round, which shows in their
low template accuracy on Loghub-2.0 (Table~\ref{tab:effectiveness}).

\subsection{Semantic-based Log Parsers}
Semantic-based parsers learn from data which tokens are variables. NuLog~\cite{nedelkoski2020nulog}
trains a model to predict masked tokens and treats hard-to-predict tokens as variables.
UniParser~\cite{liu2022uniparser} trains a token classifier on labeled logs and adds a contrastive
objective to generalize across systems. SemParser~\cite{huo2023semparser} goes further and also
extracts the meaning of each variable, such as whether it is an id or a state.
LogPPT~\cite{le2023logppt} fine-tunes a pre-trained language model with only a few labeled
examples. Because they use meaning rather than position, these parsers handle unseen patterns better
than syntax-based ones~\cite{le2023logppt,jiang2024loghub2}. The price is a training step, labeled
data for each new system or a model that transfers well, and neural inference for every message.

\subsection{LLM-based Log Parsers}
\label{sec:llm}
Large language models can read a log message and write its template without any training on the
target system. Early work asked the model directly. LogPrompt~\cite{liu2023logprompt} designs
prompts with instructions, and DivLog~\cite{xu2024divlog} retrieves similar labeled logs as
in-context examples. Later parsers focus on reducing the number of model calls, since each call is
slow and costs money. LILAC~\cite{jiang2024lilac} stores every template the model produces in an
adaptive parsing cache, so repeated patterns are answered from the cache. LogBatcher~\cite{xiao2024free}
clusters similar logs and parses a whole batch with one call, without demonstrations.
LUNAR~\cite{huang2025no} compares groups of related logs without any supervision, and
VarParser~\cite{varparser2026} uses the positions of variables to share results across logs.
CelerLog~\cite{shan2026celerlog} routes dense groups of logs to a fast statistical processor and
sends only sparse groups to the model, and EFParser~\cite{small2026beautiful} makes small, local
models practical with a dual cache and a correction step.

On Loghub-2.0, LLM-based parsers reach the highest accuracy (Table~\ref{tab:effectiveness}), but
inference remains expensive. CelerLog reports an average parsing time of 1,126\,s per dataset for
LUNAR and 772\,s for LILAC, against 90\,s for Drain~\cite{shan2026celerlog}. Most of these parsers
therefore group or cache messages before they call the model, and the speed of that first,
syntactic step bounds how many logs they can handle. Fast grouping is thus still needed even in the
newest parsers.

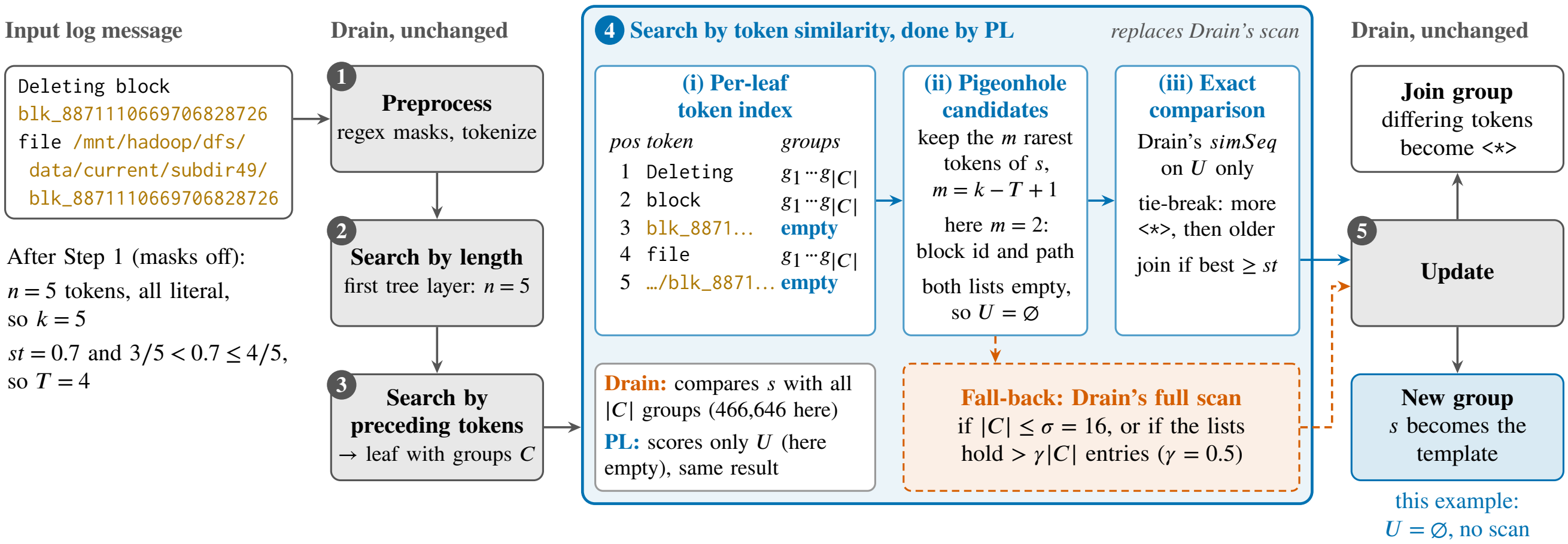
\begin{figure*}[t]
\centering
\begin{figfit}{\textwidth}%
\begin{tikzpicture}[figpicture,
  >={Stealth[length=4.2pt,width=3.6pt]},
  font=\fontsize{7.5}{9}\selectfont,
  flow/.style={->,line width=0.7pt,draw=fignline},
  plflow/.style={->,line width=0.7pt,draw=figpl},
  fb/.style={->,line width=0.7pt,draw=figdrain,dash pattern=on 2.4pt off 1.5pt},
  gridbox/.style={rounded corners=3pt,line width=0.6pt,align=center,inner sep=0pt,
    text width=\ovgw cm-0.1cm,minimum width=\ovgw cm,minimum height=\ovgh cm,anchor=north west},
  dstep/.style={gridbox,draw=fignline,fill=fignfill},
  outb/.style={gridbox,draw=fignline,fill=white},
  panel/.style={draw=figpl!70,fill=white,rounded corners=2.5pt,line width=0.6pt,
    inner sep=0pt,anchor=north west,minimum height=\ovph cm},
  lowbox/.style={rounded corners=2.5pt,line width=0.6pt,anchor=north west,inner sep=3pt,
    minimum height=\ovbh cm},
  hdr/.style={font=\fontsize{7.5}{9}\selectfont\bfseries,text=fignline,anchor=base west,inner sep=0pt},
  ptitle/.style={font=\fontsize{7.5}{8.6}\selectfont\bfseries,text=figpl,align=center,anchor=north,inner sep=0pt},
  pbody/.style={font=\fontsize{7}{8.4}\selectfont,align=center,anchor=north,inner sep=0pt},
]
\def\ovyb{5.2}
\def\ovyh{5.51}
\def\ovgw{2.4}
\def\ovgh{1.2}
\def\ovph{3.05}
\def\ovpwa{3.17}
\def\ovpw{2.08}
\def\ovpg{0.3}
\def\ovbh{1.44}
\def\ovfm{0.15}
\def\ovcg{0.42}
\def\ovlw{0.0211}
\def\ovlf{0.0158}
\pgfmathsetmacro\ovgr{(\ovph+\ovpg+\ovbh/2-2.5*\ovgh-\ovlw)/2}
\pgfmathsetmacro\ovrA{\ovyb}
\pgfmathsetmacro\ovrB{\ovyb-(\ovgh+\ovlw)-\ovgr}
\pgfmathsetmacro\ovrC{\ovyb-2*(\ovgh+\ovlw)-2*\ovgr}
\pgfmathsetmacro\ovxB{3.25+\ovlw+\ovcg}
\pgfmathsetmacro\ovxC{\ovxB+\ovgw+\ovlw+\ovcg}
\pgfmathsetmacro\ovxP{\ovxC+\ovfm}
\pgfmathsetmacro\ovxPe{\ovxP+\ovpwa+2*\ovpw+3*\ovlw+2*\ovpg}
\pgfmathsetmacro\ovxE{\ovxPe+\ovfm}
\pgfmathsetmacro\ovxD{\ovxE+\ovcg}
\pgfmathsetmacro\ovyF{\ovyb-\ovph-\ovpg-\ovbh-2*\ovlw-\ovfm}
\node[hdr] at (0,\ovyh) {Input log message};
\node[draw=fignline,fill=white,rounded corners=3pt,line width=0.6pt,anchor=north west,
  align=left,inner sep=4pt,font=\fontsize{7}{9}\selectfont\figtt,minimum width=3.25cm] (msg) at (0,\ovyb)
  {Deleting block\\ \figvar{blk\_8871110669706828726}\\ file \figvar{/mnt/hadoop/dfs/}\\ \hphantom{x}\figvar{data/current/subdir49/}\\ \hphantom{x}\figvar{blk\_8871110669706828726}};
\node[anchor=north west,align=left,text width=3.5cm,inner sep=0pt] (afterlbl) at ($(msg.south west)+(0.03,-0.32)$)
  {After Step~1 (masks off):\\[2pt]
   $n=5$ tokens, all literal,\\ so $k=5$\\[2pt]
   $st=0.7$ and $3/5<0.7\le 4/5$,\\ so $T=4$};

\node[hdr] at (\ovxB,\ovyh) {Drain, unchanged};
\node[dstep] (s1) at (\ovxB,\ovrA) {\textbf{Preprocess}\\ {\fontsize{7}{8.4}\selectfont regex masks, tokenize}};
\node[dstep] (s2) at (\ovxB,\ovrB) {\textbf{Search by length}\\ {\fontsize{7}{8.4}\selectfont first tree layer: $n=5$}};
\node[dstep] (s3) at (\ovxB,\ovrC) {\textbf{Search by}\\ \textbf{preceding tokens}\\ {\fontsize{7}{8.4}\selectfont\makebox[\linewidth]{$\rightarrow$ leaf with groups $C$}}};
\foreach \n/\k in {s1/1,s2/2,s3/3} \node at ($(\n.north west)+(0.13,-0.13)$) {\figcnum{\k}};
\draw[flow] (s1) -- (s2);
\draw[flow] (s2) -- (s3);
\draw[flow] (msg.east |- s1.west) -- (s1.west);

\node[panel,minimum width=\ovpwa cm] (p1) at (\ovxP,\ovyb) {};
\node[panel,minimum width=\ovpw cm] (p2) at ($(p1.north east)+(\ovpg,0)$) {};
\node[panel,minimum width=\ovpw cm] (p3) at ($(p2.north east)+(\ovpg,0)$) {};
\node[ptitle] (t1) at ($(p1.north)+(0,-0.1)$) {(i) Per-leaf\\ token index};
\node[pbody] at ($(t1.south)+(0,-0.12)$) {%
  \begin{tabular}{@{}c@{\;}l@{\;}l@{}}
  \textit{pos} & \textit{token} & \textit{groups}\\[1.5pt]
  1 & \figtok{Deleting} & $g_1\figcdots g_{|C|}$\\
  2 & \figtok{block}    & $g_1\figcdots g_{|C|}$\\
  3 & \figvar{\figtok{blk\_8871}\figell} & \textcolor{figpl}{\textbf{empty}}\\
  4 & \figtok{file}     & $g_1\figcdots g_{|C|}$\\
  5 & \figvar{\figtok{\figttell/blk\_8871}\figell} & \textcolor{figpl}{\textbf{empty}}\\
  \end{tabular}};
\node[ptitle] (t2) at ($(p2.north)+(0,-0.1)$) {(ii) Pigeonhole\\ candidates};
\node[pbody,text width=\ovpw cm-0.1cm] at ($(t2.south)+(0,-0.12)$) {%
  keep the $m$ rarest\\ tokens of $s$,\\ $m=k-T+1$\\[3pt]
  here $m=2$:\\ block id and path\\[3pt]
  both lists empty,\\ so $U=\varnothing$};
\node[ptitle] (t3) at ($(p3.north)+(0,-0.1)$) {(iii) Exact\\ comparison};
\node[pbody,text width=\ovpw cm-0.1cm] at ($(t3.south)+(0,-0.12)$) {%
  Drain's $\mathit{simSeq}$\\ on $U$ only\\[3pt]
  tie-break: more\\ \figwc{}, then older\\[3pt]
  join if best $\ge st$};
\draw[plflow] (p1.east) -- (p2.west);
\draw[plflow] (p2.east) -- (p3.west);
\node[lowbox,draw=fignline!60,fill=white,align=left,text width=\ovpwa cm-6pt,
  font=\fontsize{7}{8.4}\selectfont] (cmp) at ($(p1.south west)+(0,-\ovpg)$)
  {\textbf{\textcolor{figdrain}{Drain:}} compares $s$ with all $|C|$ groups (466,646 here)\\[2pt]
   \textbf{\textcolor{figpl}{PL:}} scores only $U$ (here empty), same result};
\node[lowbox,draw=figdrain,fill=figdrain!10,dash pattern=on 2.4pt off 1.5pt,align=center,
  text width=2*\ovpw cm+\ovpg cm+0.6pt-6pt] (fbk) at ($(p2.south west)+(0,-\ovpg)$)
  {\textbf{\textcolor{figdrain}{Fall-back: Drain's full scan}}\\ if $|C|\le\sigma=16$, or if the lists\\ hold $>\gamma|C|$ entries ($\gamma=0.5$)};
\draw[fb] (p2.south) -- (p2.south |- fbk.north);

\begin{scope}[on background layer]
\node[draw=figpl,fill=figpl!8,rounded corners=4pt,line width=0.9pt,inner sep=0pt,
  fit={(\ovxC+\ovlf,\ovyb+0.68-\ovlf) (\ovxE-\ovlf,\ovyF+\ovlf)}] (s4) {};
\end{scope}
\node[anchor=base west,font=\fontsize{7.5}{9}\selectfont,inner sep=0pt] at (\ovxC+\ovfm,\ovyh)
  {\figcnum[figpl]{4}~\textbf{\textcolor{figpl}{Search by token similarity, done by PL}}};
\node[anchor=base east,font=\fontsize{7}{9}\selectfont\itshape,text=fignline,inner sep=0pt] at (\ovxE-\ovfm,\ovyh)
  {replaces Drain's scan};
\draw[flow] (s3.east) -- (s3.east -| s4.west);

\node[hdr] at (\ovxD,\ovyh) {Drain, unchanged};
\node[outb] (join) at (\ovxD,\ovrA) {\textbf{Join group}\\ differing tokens\\ become \figwc{}};
\node[dstep] (s5) at (\ovxD,\ovrB) {\textbf{Update}};
\node at ($(s5.north west)+(0.13,-0.13)$) {\figcnum{5}};
\node[outb,draw=figpl,fill=figpl!15] (new) at (\ovxD,\ovrC) {\textbf{New group}\\ $s$ becomes the\\ template};
\node[anchor=north,align=center,text=figpl,inner sep=0pt] at ($(new.south)+(0,-0.12)$) {this example:\\ $U=\varnothing$, no scan};
\def\ovda{0.15}
\draw[plflow] ($(p3.east |- s5.west)+(0,\ovda)$) -- ($(s5.west)+(0,\ovda)$);
\draw[fb] (fbk.east) -| ($(s4.east |- s5.west)+(\ovcg/2,-\ovda)$) -- ($(s5.west)+(0,-\ovda)$);
\draw[flow] (s5.north) -- (join.south);
\draw[flow] (s5.south) -- (new.north);
\end{tikzpicture}
\end{figfit}%

\caption{Overview of \tool{}. Drain's Steps~1--3 and~5 are unchanged. \tool{} replaces Step~4:
(i)~a per-leaf index maps (position, token) pairs to groups, (ii)~by the pigeonhole principle a
qualifying group must share one of the message's $m=k-T+1$ rarest tokens, and (iii)~only these
candidates are scored with Drain's own $\mathit{simSeq}$ and tie-break. For small leaves or long
lists \tool{} falls back to Drain's full scan. For the HDFS message shown, the unmasked block id has
an empty list, so \tool{} opens a new group without scanning the leaf.}
\label{fig:flow}
\end{figure*}

\subsection{Drain}
\label{sec:drain}
Drain~\cite{he2017drain} is a baseline in both benchmarks~\cite{zhu2019benchmarks,jiang2024loghub2} and in the LLM-based parsers above~\cite{jiang2024lilac,huang2025no,shan2026celerlog}, and it is the one we build on. We use the original algorithm~\cite{he2017drain} as implemented in the
logparser toolkit of Loghub~\cite{zhu2019benchmarks}, which is the version these benchmarks
evaluate. It parses online with a parse tree of fixed depth $d$ and handles each message
in five steps (Fig.~\ref{fig:flow}).
\textbf{Step 1, preprocess.} User-supplied regular expressions replace known variables, such as IP
addresses, by \texttt{<*>}, and the content is split into tokens.
\textbf{Step 2, search by length.} The first tree layer selects a node by the number of tokens $n$,
since messages of the same event usually have the same length.
\textbf{Step 3, search by preceding tokens.} The next $d{-}2$ layers follow the first tokens of the
message. At each node the message follows the child for its token if one exists. Otherwise, a token that
contains a digit, or any token once the node already has \texttt{maxChild} children, follows a
shared \texttt{<*>} child, which keeps the tree from growing too wide. The path ends in a leaf,
which stores a list of \emph{log groups}, each with a template.
\textbf{Step 4, search by token similarity.} The message $s$ is compared with the template $t$ of
\emph{every} group in the leaf using
\[
\mathit{simSeq}(t,s)=\frac{1}{n}\sum_{i=1}^{n}\mathit{equ}(t_i,s_i),
\]
where $\mathit{equ}(t_i,s_i)=1$ if $t_i=s_i$ and $t_i$ is not \texttt{<*>}, and $0$ otherwise. The
group with the highest similarity is selected. Ties go to the template with more \texttt{<*>}; any remaining tie goes to the older group, because
the implementation scans the leaf in creation order. The message joins this group if the similarity is at least the threshold
$st$.
\textbf{Step 5, update.} On a join, every position where the template and the message differ becomes
\texttt{<*>}. Otherwise the message becomes the template of a new group in the leaf.

Steps 1--3 and 5 take time proportional to the message length $n$. Step 4 takes time proportional
to $|C|\cdot n$, where $|C|$ is the number of groups in the leaf. Drain's authors treat $|C|$ as a
small constant in their complexity analysis, because ``the number of log groups is far less than
that of log messages''~\cite{he2017drain}. This is why Drain is fast, and it is also where it can fail.

The same authors later proposed an extended Drain, released only as a preprint~\cite{he2018dag}. It routes each
message by its first or last token, chosen with a digit and punctuation rule, divides the similarity
by the number of non-\texttt{<*>} template tokens, gives every group its own threshold that rises as
the template gains \texttt{<*>}, first tries the group matched last, and can optionally merge groups.
Its prototype remained in a development branch of logparser~\cite{logparserdev} and is not the
version the benchmarks evaluate~\cite{zhu2019benchmarks,jiang2024loghub2}, so we study the original
algorithm. Section~\ref{sec:discussion} explains why the extension would need a different filter.

\subsection{The Problem: Exploding Leaves}
\label{sec:motivation}

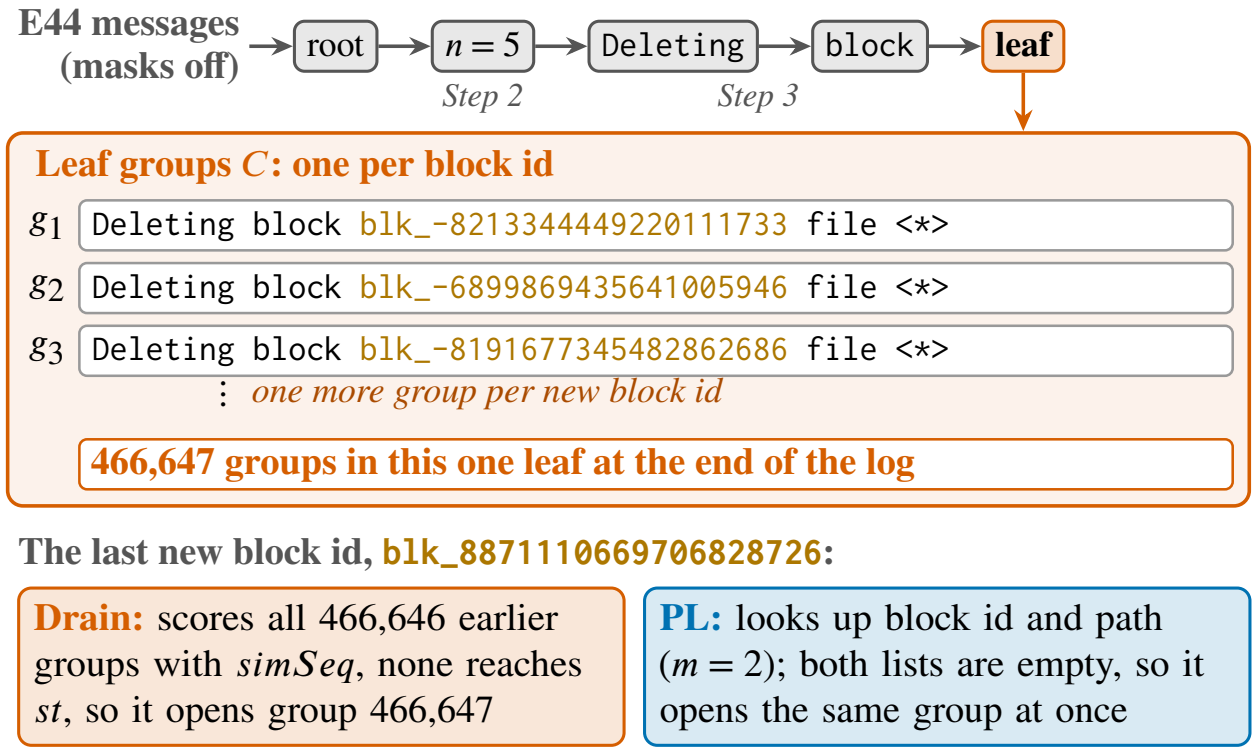
\begin{figure}[pos=t]
\centering
\begin{figfit}{\columnwidth}%
\begin{tikzpicture}[figpicture,
  >={Stealth[length=4.2pt,width=3.6pt]},
  font=\fontsize{7.5}{9}\selectfont,
  flow/.style={->,line width=0.7pt,draw=fignline},
  tn/.style={draw=fignline,fill=fignfill,rounded corners=2pt,line width=0.6pt,inner xsep=2.5pt,inner ysep=1.6pt,
    font=\fontsize{7}{8}\selectfont,text height=5.2pt,text depth=1.4pt,anchor=west},
  card/.style={draw=fignline!60,fill=white,rounded corners=1.5pt,line width=0.5pt,anchor=north west,
    font=\fontsize{7}{8}\selectfont\figtt,inner xsep=2.5pt,inner ysep=1.6pt,text height=5.2pt,
    text depth=1.4pt,text width=7.77cm,align=left,execute at begin node={\spaceskip=0pt\relax}},
  gl/.style={font=\fontsize{7.5}{8}\selectfont,anchor=east,inner sep=0pt},
  hdr/.style={font=\fontsize{7.5}{9}\selectfont\bfseries,text=fignline,anchor=west,inner sep=0pt},
  stp/.style={font=\fontsize{6.5}{7}\selectfont\itshape,text=fignline,anchor=north,inner sep=0pt},
]
\def\ga{0.36}
\node[hdr,align=right,font=\fontsize{7.5}{8.5}\selectfont\bfseries] (in) at (0,0) {E44 messages\\ (masks off)};
\node[tn] (root) at ($(in.east)+(\ga,0)$) {root};
\node[tn] (len) at ($(root.east)+(\ga,0)$) {$n=5$};
\node[tn,font=\fontsize{7}{8}\selectfont\figtt] (w1) at ($(len.east)+(\ga,0)$) {Deleting};
\node[tn,font=\fontsize{7}{8}\selectfont\figtt] (w2) at ($(w1.east)+(\ga,0)$) {block};
\node[tn,draw=figdrain,fill=figdrain!20,font=\fontsize{7}{8}\selectfont\bfseries] (leaf) at ($(w2.east)+(\ga,0)$) {leaf};
\draw[flow] ($(in.east)+(0.06,0)$) -- (root);
\draw[flow] (root) -- (len);
\draw[flow] (len) -- (w1);
\draw[flow] (w1) -- (w2);
\draw[flow] (w2) -- (leaf);
\node[stp] at ($(len.south)+(0,-0.07)$) {Step 2};
\node[stp] at ($(w1.south west)!0.5!(w2.south east)+(0,-0.07)$) {Step 3};
\node[hdr,text=figdrain,anchor=north west] (lh) at ($(0,0 |- leaf.south)+(0.12,-0.52)$)
  {Leaf groups $C$: one per block id};
\node[card] (g1) at ($(lh.south west)+(0.3,-0.1)$)
  {Deleting block \figvar{blk\_-8213344449220111733} file <*>};
\node[card,below=0.07 of g1.south west,anchor=north west] (g2)
  {Deleting block \figvar{blk\_-6899869435641005946} file <*>};
\node[card,below=0.07 of g2.south west,anchor=north west] (g3)
  {Deleting block \figvar{blk\_-8191677345482862686} file <*>};
\node[inner sep=0pt,anchor=north] (dots) at ($(g3.south west)+(1.0,-0.02)$) {\figvdots};
\node[anchor=west,font=\fontsize{7}{8}\selectfont\itshape,text=figdrain!80!black,inner sep=0pt]
  at ($(dots.east)+(0.15,0.0)$) {one more group per new block id};
\node[card,draw=figdrain,font=\fontsize{7.5}{9}\selectfont\bfseries,text=figdrain,anchor=north west]
  (gN) at ($(g3.south west)+(0,-0.42)$) {466,647 groups in this one leaf at the end of the log};
\foreach \g/\l in {g1/1,g2/2,g3/3} \node[gl] at ($(\g.west)+(-0.07,0)$) {$g_{\l}$};
\begin{scope}[on background layer]
\node[draw=figdrain,fill=figdrain!8,rounded corners=3pt,line width=0.7pt,inner sep=3pt,
  fit={(lh) (g1) (gN) ($(g1.west)+(-0.38,0)$)}] (L) {};
\end{scope}
\draw[flow,draw=figdrain] (leaf.south) -- (leaf.south |- L.north);
\node[hdr,anchor=north west] (nh) at ($(0,0 |- L.south)+(0,-0.2)$)
  {The last new block id, \figtok{\figvar{blk\_8871110669706828726}}:};
\node[draw=figdrain,fill=figdrain!15,rounded corners=2.5pt,line width=0.6pt,anchor=north west,align=left,
  text width=3.96cm,inner sep=3pt] (dr) at ($(nh.south west)+(0,-0.1)$)
  {\textbf{\textcolor{figdrain}{Drain:}} scores all 466,646 earlier groups with $\mathit{simSeq}$, none reaches $st$, so it opens group 466,647};
\node[draw=figpl,fill=figpl!15,rounded corners=2.5pt,line width=0.6pt,anchor=north west,align=left,
  text width=3.96cm,inner sep=3pt] (pg) at ($(dr.north east)+(0.12,0)$)
  {\textbf{\textcolor{figpl}{PL:}} looks up block id and path ($m=2$); both lists are empty, so it opens the same group at once};
\end{tikzpicture}
\end{figfit}%

\caption{How a missed identifier makes a Drain leaf explode. With masks off, Steps~2--3 send every
message of the HDFS event E44 (\texttt{Deleting block <*> file <*>}) to the same leaf, and each new
block id opens a new group, so the leaf grows to \stHDFSLeafMax{} groups (a block deleted again from another path turns the path of its template into \texttt{<*>}).
Drain compares every later message with all of them, while \tool{} looks up the rare token, finds an
empty list and decides at once.}
\label{fig:example}
\end{figure}

The assumption that $|C|$ is small is really an assumption about masking. It holds only if Step~1
replaces every value that changes from line to line. A single generic configuration cannot
guarantee this across systems, and even a per-system configuration misses values that appear only
after a software update. When an identifier slips through, every message with a new value opens a
new group in the \emph{same} leaf, because the event's constant prefix routes all of them there
(Fig.~\ref{fig:example}). The leaf then grows by one group per identifier, that is, linearly with
the log, and Step~4 makes the total cost quadratic. Table~\ref{tab:stress} shows the effect on real
logs. A single Spark leaf reaches \stSparkLeafMax{} groups and a single HDFS leaf \stHDFSLeafMax{},
and within its time budget Drain processes only \stHDFSDrainPct\,\% of HDFS and
\stSparkDrainPct\,\% of Spark.

The usual fixes trade this problem for a different one. Drain3~\cite{drain3} can cap the number of
groups and evict the least recently used one. A parser can also remember only the last match, as the
extended Drain does~\cite{he2018dag}, or compare the message with a random sample of the groups. Each of these changes which group a message
joins, so the templates, and every result computed from them, are no longer reproducible. What is
needed is a way to obtain exactly Drain's groups, only faster.

\subsection{Candidate Filtering in Similarity Search}
Finding all items that agree with a query on enough positions is a classic problem in databases
and information retrieval. The \emph{count filter} of approximate string
joins~\cite{gravano2001qgram,sarawagi2004setjoins,li2008merging}, prefix
filtering~\cite{chaudhuri2006primitive,bayardo2007allpairs,xiao2008ppjoin}, and multi-index hashing
for Hamming distance~\cite{manku2007simhash,norouzi2014mih,qin2018pigeonring} all rest on the
pigeonhole principle. An item that is close enough to the query must match it exactly on at least
one of several chosen parts, so only the items that share such a part need to be checked. \tool{}
applies this idea to Drain's Step~4. Two things are specific to Drain. The indexed templates keep
changing as positions turn into \texttt{<*>}, and the answer must be exactly Drain's choice,
including its tie-breaking, not merely the set of similar groups. Unlike classic static formulations of prefix
filtering, which index records by a fixed global token order, Drain operates online
over templates whose literal tokens continuously turn into \texttt{<*>} placeholders. \tool{} therefore
adapts the count-filter principle to maintain a dynamic per-leaf index and selects the $m$ rarest tokens
locally within the target leaf.

Other recent work speeds up parsing by changing how messages are grouped.
LogLSHD~\cite{huang2025loglshd} groups messages with locality-sensitive hashing and reports a large
reduction in parsing time compared with Drain, and ByteBrain~\cite{li2025bytebrain} combines
hierarchical clustering with hashing to parse logs at high throughput as a cloud service. Both are
new parsers whose groups differ from Drain's, whereas \tool{} leaves Drain's output unchanged.
The closest engineering prior work is the Go implementation of Drain3 by Axiom~\cite{axiomdrain3},
which also prefilters the leaf comparison, using the first and last literal tokens of each template.
In that implementation the prefilter belongs to a matcher that is built once training has
finished, so it indexes a fixed set of templates by fixed anchor positions, and it comes with no
exactness guarantee. In \S\ref{sec:rq3} we compare \tool{} with our own Python re-implementation of
such an anchor prefilter, not with Axiom's Go code. \tool{} instead picks the rarest tokens of each message, keeps working while the templates
change, and provably returns Drain's group.

\section{Methodology}
\label{sec:method}

\subsection{Overview}
\tool{} keeps Drain exactly as it is and replaces only Step~4, the comparison of a message with
every group in its leaf (Fig.~\ref{fig:flow}). Steps 1--3 still route the message to a leaf, and
Step~5 still updates the chosen template or creates a new group. Instead of scanning the whole
leaf, \tool{} first selects a small set of \emph{candidate} groups that are the only ones able to
reach the similarity threshold, and compares the message with those only. \tool{} has three parts. A candidate selection step based on the pigeonhole principle decides
which groups can still qualify (\S\ref{sec:select}). An exact comparison of these candidates
reproduces Drain's choice (\S\ref{sec:match}). A small token index per leaf finds the candidates
quickly and stays correct as templates change (\S\ref{sec:index}). We then show why the result is
identical to Drain's and what it costs (\S\ref{sec:correct}).

\subsection{Candidate Selection with the Pigeonhole Principle}\label{sec:select}
Let the message have $n$ tokens and let $T$ be the smallest number of matching tokens for which
$T/n\ge st$. A group can be chosen only if its template matches at least $T$ of the message's
tokens. Tokens of the message that are \texttt{<*>} never match, because Drain's similarity skips
every template position that is \texttt{<*>} and no other template token equals \texttt{<*>}, so suppose $k$ tokens are real
words. A qualifying template can then miss at most $k-T$ of them. Now pick any $m=k-T+1$ of these
tokens. The template cannot miss all of them, so it matches at least one. This is the pigeonhole
principle. Consequently, only groups whose template contains one of the $m$ picked tokens at the
same position can qualify. \tool{} picks the $m$ tokens that are \emph{rarest} in the leaf, that is, whose (position,
token) pairs occur in the fewest templates. This keeps the candidate set small, although it does
not always minimize it, because two lists can share groups.

To find these groups quickly, \tool{} keeps for each leaf a small index that maps a (position,
token) pair to the groups whose template has that token at that position.

\textbf{Example.} Take the last new HDFS message of Fig.~\ref{fig:example} in the stress setting
(no masks, $st=0.7$),
\begin{center}\footnotesize
\texttt{Deleting block blk\_8871110669706828726 file}\\
\texttt{/mnt/.../subdir49/blk\_8871110669706828726}
\end{center}
\noindent It has $n=5$ tokens, all of them real words, so $k=5$. Since $3/5<0.7\le4/5$, we get
$T=4$ and $m=5-4+1=2$. A qualifying template must match four of the five words, so it must contain
at least one of any two of them. The two rarest words are the new block id and the file path that
contains it. No group in the leaf contains either, so both index lists are empty, no group can
qualify, and \tool{} opens a new group immediately. Drain reaches the same decision only after
comparing the message with all \stHDFSLeafMaxPrev{} earlier groups of the leaf.

\begin{algorithm}[t]
\caption{Step 4 of Drain with the pigeonhole leaf match}
\label{alg:pl}
\begin{algorithmic}[1]
\Require leaf with groups $C$ and its token index; message $s$ with $n$ tokens; threshold $st$
\Ensure the group that $s$ joins, or \textup{\textsc{None}} (create a new group)
\If{$C$ has at most $\sigma$ groups}
  \State \Return \Call{DrainScan}{$C,s$}
\EndIf
\State $T\gets$ smallest number of matching tokens with $T/n\ge st$
\State $m\gets$ (number of tokens of $s$ that are not \texttt{<*>}) $-\,T+1$
\If{$m\le 0$} \Return \textup{\textsc{None}} \EndIf
\State $R\gets$ the $m$ tokens of $s$ with the shortest index lists
\If{all lists of $R$ are empty} \Return \textup{\textsc{None}} \Comment{e.g.\ a new id}
\EndIf
\If{the lists of $R$ hold more than $\gamma\,|C|$ entries}
  \State \Return \Call{DrainScan}{$C,s$} \Comment{filter would not help}
\EndIf
\State $U\gets$ all groups in the lists of $R$ \Comment{the candidates}
\State $g\gets$ the group in $U$ with the highest $\mathit{simSeq}$ (Drain's tie-break)
\State \Return $g$ if $\mathit{simSeq}(g,s)\ge st$, else \textup{\textsc{None}}
\end{algorithmic}
\end{algorithm}

\subsection{The Pigeonhole Leaf Match}\label{sec:match}
Algorithm~\ref{alg:pl} shows the new Step~4. \textup{\textsc{DrainScan}} is Drain's original comparison with
every group. It is used in two cases where it is cheaper than the filter, namely when the leaf is small
($\sigma=16$ groups) and when the selected lists hold more than $\gamma|C|$ entries in total, counting a
group once per list ($\gamma=0.5$). Both rules only choose
between two procedures that give the same answer, so they affect speed, never the result. The
candidates are compared with Drain's own $\mathit{simSeq}$ and Drain's tie-break (more
\texttt{<*>}, then the older group).

\subsection{Maintaining the Token Index}\label{sec:index}
Templates change in only one way, when a token becomes
\texttt{<*>} (Step~5). So a token that matches a template now has been in that template since the
group was created. It is therefore enough to index each group once, when \tool{} first sees it in
the leaf; the index never needs updates or deletions. An entry whose token has since become
\texttt{<*>} only adds a candidate, which the exact comparison then rejects. The index is therefore a
superset of the current matches. It has one entry per literal token of each template at the time the
group is indexed, so its size is at most the total length of the templates when they were created,
plus the overhead of the lookup tables (measured in \S\ref{sec:eval}). Such stale entries can also make a
list look longer than its current matches, which may change which tokens count as rarest; this affects
speed, never the result. Because stale entries only create a bounded superset of at most one entry per
original literal token, they never affect correctness. In long-running production streams where many
templates gradually generalize, a periodic lazy compaction, which rebuilds a leaf's index whenever the
ratio of stale entries exceeds a configurable threshold, could reclaim memory and restore exact list-length
estimates without altering Drain's output; we have not implemented it. This also makes
\tool{} a pure add-on, since it is a subclass of the reference Drain that overrides only the leaf
comparison and builds its index from the leaf list itself.

\subsection{Correctness and Cost}\label{sec:correct}
The argument relies on four properties of the reference implementation of Drain used in our experiments. Groups are only appended to a leaf
(never evicted, merged or reordered), templates only change by turning tokens into \texttt{<*>},
group ids increase in creation order, and every group is scored with the same similarity, the number
of matching tokens divided by $n$, against the same threshold $st$. All groups of a leaf have the
same length $n$ as the message, because Step~2 routes by length, and we assume $n\ge1$, since the
reference similarity divides by $n$; no message of the \nSys{} Loghub-2.0 logs is empty after
preprocessing, with or without masks. Drain scans the leaf in creation order and keeps the first group
with the highest similarity and, among those, the most \texttt{<*>}. Because ids increase along the leaf
list, this is the group with the largest key $\kappa(g)=(\mathit{simSeq}(g,s),\,w(g),\,-\mathit{id}(g))$ in
lexicographic order, where $w(g)$ is the number of \texttt{<*>} in the template. Drain accepts it if
$\mathit{simSeq}\ge st$.

\begin{theorem}[exactness]
\label{thm:exact}
For every non-empty message, Algorithm~\ref{alg:pl} returns the same group as Drain's Step~4, or \textup{\textsc{None}}
exactly when Drain creates a new group.
\end{theorem}
\begin{proof}
Let $g^\star$ be the group with the largest key $\kappa$ in the leaf. Drain returns $g^\star$ if
$\mathit{simSeq}(g^\star,s)\ge st$ and creates a new group otherwise; in the second case no group of the
leaf reaches $st$, because none has a higher similarity than $g^\star$. We check every return path of
Algorithm~\ref{alg:pl}. (i)~The fall-backs (small leaf, long lists, and in the implementation also $st\le0$) call Drain's own scan, so they return
Drain's answer. (ii)~If $m\le0$, the message has fewer than $T$ real tokens, so no template can match
$T$ of them and no group reaches $st$; Drain also creates a new group. (iii)~Otherwise, any group that
reaches $st$ matches at least $T$ of the $k$ real tokens and so, by the pigeonhole argument, at least
one of the $m$ selected tokens at its position. It then appears in that token's index list, because a
token that matches a template now was in it when the group was indexed (\S\ref{sec:index}). Hence every
group that reaches $st$ is in $U$. If all selected lists are empty, $U$ is empty, no group reaches $st$,
and both procedures create a new group. (iv)~If $U$ is not empty and $g^\star$ reaches $st$, then
$g^\star\in U$, and \tool{} scores every member of $U$ with Drain's $\mathit{simSeq}$ and the same key, so it
picks $g^\star$, the maximum of $\kappa$ over the leaf and hence over $U$. If $g^\star$ does not reach $st$,
no member of $U$ does either, and the final threshold test returns \textup{\textsc{None}}.
\end{proof}

\textbf{Cost.} Let $L_1,\dots,L_m$ be the selected index lists. A decision costs
$O(k\log k+\sum_i|L_i|+|U|\,n)$ for sorting the list lengths, forming the union and scoring the
candidates, plus $O(n)$ amortized per new group for indexing it once. When a message carries fresh
values (new ids, sizes or addresses), their lists are empty or short, and the decision costs about
$O(n\log n)$, independent of the leaf size. This is exactly the case that makes Drain quadratic. When
the selected lists are long, the cost gate hands the message to Drain's scan, so in the worst case
\tool{} does Drain's $O(|C|\,n)$ work plus the index lookups, and its total cost is quadratic like
Drain's.

\section{Evaluation}
\label{sec:eval}

We evaluate \tool{} to answer four research questions:

\noindent\textbf{RQ1 (Effectiveness).} Does \tool{} preserve Drain's parsing accuracy?

\noindent\textbf{RQ2 (Cost).} How much does \tool{} reduce parsing time under standard settings?

\noindent\textbf{RQ3 (Scalability).} How does \tool{} behave on identifier-heavy leaves where
Drain's scan is quadratic?

\noindent\textbf{RQ4 (Exactness \& sensitivity).} Does \tool{} return exactly Drain's result across configurations,
and are its two speed knobs harmless?

\subsection{Experimental Setup}

\textbf{Datasets.} We use all \nSys{} datasets of Loghub-2.0~\cite{jiang2024loghub2},
the standard large-scale log-parsing benchmark, summarized in Table~\ref{tab:dataset}. They span
distributed systems, supercomputers, operating systems, server and mobile applications, and range
from 21{,}320 to \maxLogsM\,M messages (over \nLogsTotal{} in total).

\begin{table}[t]
\footnotesize
\centering
\caption{The 14 Loghub-2.0 datasets used in our evaluation.}
\label{tab:dataset}
\begin{tabular}{lrr}
\toprule
\textbf{Dataset} & \textbf{\# Logs} & \textbf{\# Templates} \\
\midrule
Apache & 51,978 & 29 \\
BGL & 4,631,261 & 320 \\
Hadoop & 179,993 & 236 \\
HDFS & 11,167,740 & 46 \\
HealthApp & 212,394 & 156 \\
HPC & 429,988 & 74 \\
Linux & 23,921 & 338 \\
Mac & 100,314 & 626 \\
OpenSSH & 638,947 & 38 \\
OpenStack & 207,632 & 48 \\
Proxifier & 21,320 & 11 \\
Spark & 16,075,117 & 236 \\
Thunderbird & 16,601,745 & 1,241 \\
Zookeeper & 74,273 & 89 \\
\bottomrule
\end{tabular}
\end{table}

\textbf{Baselines.} The direct baseline is the reference implementation of
Drain~\cite{he2017drain} in the logparser toolkit, with the \texttt{regex} module replaced by
Python's \texttt{re}, which reproduces its published Loghub-2.0 accuracy. To place Drain and \tool{}
among current parsers, we also report the effectiveness of representative syntax-based parsers
(AEL~\cite{jiang2008abstracting}, Brain~\cite{yu2023brain}) and LLM-based parsers
(LILAC~\cite{jiang2024lilac}, LogBatcher~\cite{xiao2024free}, LUNAR~\cite{huang2025no}), quoting
their per-system results from CelerLog~\cite{shan2026celerlog}.

\textbf{Configurations.} We run Drain and \tool{} in two settings. The \emph{LogPub} setting uses
the per-system masks and thresholds published with Loghub-2.0~\cite{jiang2024loghub2}, which is
how Drain is normally evaluated. The \emph{stress} setting (masks off, $st{=}0.7$) models a single
generic configuration that misses identifiers, and reproduces the exploding leaf of
\S\ref{sec:motivation}; we use it for RQ3.

\textbf{Metrics.} Following the Loghub-2.0 benchmark~\cite{jiang2024loghub2} and
recent work~\cite{shan2026celerlog}, we report \emph{parsing effectiveness} with four metrics and
\emph{parsing cost} with wall-clock time.
\begin{itemize}[leftmargin=*]
\item \textbf{Grouping Accuracy (GA)}: the fraction of messages assigned to their correct ground-truth
group.
\item \textbf{Parsing Accuracy (PA)}: the fraction of messages whose every token is correctly labeled
constant or variable.
\item \textbf{F1 of Grouping Accuracy (FGA)}: the harmonic mean of grouping precision and recall at the
\emph{template} level.
\item \textbf{F1 of Template Accuracy (FTA)}: the harmonic mean of template precision and recall, where a
template is correct only if both its grouping and its text match the ground truth.
\item \textbf{Parsing time}: end-to-end wall-clock time to parse a dataset (read, mask, route, match,
generalize).
\end{itemize}
\textbf{Environment and implementation.} \tool{} is implemented as a subclass of the
reference Drain that overrides only the leaf match (Algorithm~\ref{alg:pl}) and shares all other
code, so any difference in time is due to the leaf match alone. All runs use one CPython~\hwPy{}
process on an \hwCpu{} (\hwCpus{} logical CPUs) in a WSL2 Linux~\hwKernel{} virtual machine with \hwRam\,GB of RAM. The LogPub times (RQ2) are medians of \lpPasses{} passes over all
systems, run one job at a time, with the order of Drain and \tool{} alternating between passes; times
include reading, masking and parsing. Each pass is a fresh Python process, without a warm-up run or
CPU pinning, and all reported times come from runs without profiling instrumentation. The 95\,\%
intervals of a speedup resample the ten Drain times and the ten \tool{} times independently
(4{,}000 bootstrap resamples) and take the ratio of their medians. The stress runs (RQ3) are single runs, and the synthetic
experiments state their repeats. Because \tool{} returns exactly Drain's result, its GA/PA/FGA/FTA are, by construction, those of Drain;
we report them to confirm exactness and to place \tool{} on the standard benchmark.

\subsection{RQ1: Effectiveness}

Table~\ref{tab:effectiveness} reports GA, PA, FGA and FTA on every system for the baselines and for
Drain with the pigeonhole leaf match. Under these settings both parsers finish every system, and \tool{} produces the same group ids and the same templates as Drain on every line of every system, so its four metrics are \emph{identical} to Drain's
(GA \meanGA, PA \meanPA, FGA \meanFGA, FTA \meanFTA{} on average). \tool{} thus neither improves nor degrades parsing quality. It is an accuracy-neutral accelerator,
which approximate speed-ups such as evicting groups, caching or sampling cannot offer.

\begin{table*}[t]
\scriptsize
\centering
\setlength{\tabcolsep}{2.6pt}
\caption{Parsing effectiveness on the 14 Loghub-2.0 systems (best per column in bold). Baseline rows are quoted from Shan et al.~\cite{shan2026celerlog} (LILAC without ICL; `--': 24\,h timeout). The last row is our own run of Drain with the LogPub settings; \tool{} returns exactly Drain's result, so every metric is identical with and without it. Small differences to the published Drain row come from the different scorer and setup.}
\label{tab:effectiveness}
\begin{adjustbox}{max width=\textwidth}
\begin{tabular}{ll|cccccccccccccc|c}
\toprule
\textbf{Method} &  & Apache & BGL & Hadoop & HDFS & HApp & HPC & Linux & Mac & OSSH & OStack & Proxi & Spark & Tbird & Zook & \textbf{Avg.} \\
\midrule
\multicolumn{17}{l}{\textit{Syntax-based parsers}} \\
\multirow{4}{*}{Drain (published)} & GA & \textbf{1.000} & 0.919 & 0.921 & 0.999 & 0.862 & 0.793 & 0.686 & 0.761 & 0.707 & 0.752 & 0.692 & 0.888 & 0.831 & 0.994 & 0.843 \\
 & PA & 0.727 & 0.456 & 0.546 & 0.569 & 0.312 & 0.721 & 0.112 & 0.381 & 0.586 & 0.020 & 0.688 & 0.559 & 0.219 & 0.844 & 0.481 \\
 & FGA & \textbf{1.000} & 0.624 & 0.785 & 0.935 & 0.010 & 0.309 & 0.778 & 0.230 & 0.872 & 0.007 & 0.206 & 0.861 & 0.237 & 0.904 & 0.554 \\
 & FTA & 0.517 & 0.204 & 0.394 & 0.478 & 0.004 & 0.147 & 0.262 & 0.070 & 0.487 & 0.002 & 0.176 & 0.448 & 0.072 & 0.627 & 0.278 \\
\multirow{4}{*}{AEL} & GA & \textbf{1.000} & 0.915 & 0.823 & 0.999 & 0.725 & 0.748 & \textbf{0.917} & 0.797 & 0.705 & 0.743 & 0.974 & -- & 0.786 & \textbf{0.996} & 0.856 \\
 & PA & 0.727 & 0.455 & 0.540 & 0.569 & 0.311 & 0.741 & 0.093 & 0.269 & 0.364 & 0.020 & 0.677 & -- & 0.166 & 0.842 & 0.444 \\
 & FGA & \textbf{1.000} & 0.587 & 0.117 & 0.764 & 0.008 & 0.201 & 0.812 & 0.793 & 0.689 & 0.682 & 0.667 & -- & 0.116 & 0.788 & 0.556 \\
 & FTA & 0.517 & 0.176 & 0.060 & 0.494 & 0.003 & 0.133 & 0.259 & 0.211 & 0.333 & 0.141 & 0.417 & -- & 0.036 & 0.475 & 0.250 \\
\multirow{4}{*}{Brain} & GA & 0.997 & 0.940 & 0.503 & 0.960 & 0.865 & 0.800 & 0.790 & 0.808 & 0.663 & \textbf{1.000} & 0.521 & 0.838 & 0.792 & 0.993 & 0.819 \\
 & PA & 0.262 & 0.435 & 0.123 & 0.722 & 0.308 & 0.662 & 0.067 & 0.324 & 0.261 & 0.149 & 0.687 & 0.556 & 0.199 & 0.818 & 0.398 \\
 & FGA & 0.933 & 0.756 & 0.511 & 0.759 & 0.864 & 0.400 & 0.749 & 0.737 & 0.759 & \textbf{1.000} & 0.737 & 0.207 & 0.748 & 0.798 & 0.711 \\
 & FTA & 0.433 & 0.179 & 0.188 & 0.437 & 0.411 & 0.184 & 0.230 & 0.277 & 0.299 & 0.312 & 0.421 & 0.086 & 0.260 & 0.546 & 0.305 \\
\midrule
\multicolumn{17}{l}{\textit{LLM-based parsers}} \\
\multirow{4}{*}{LILAC} & GA & \textbf{1.000} & 0.880 & 0.915 & \textbf{1.000} & \textbf{0.999} & 0.871 & 0.641 & 0.750 & 0.672 & 0.554 & 0.059 & 0.892 & 0.820 & 0.993 & 0.789 \\
 & PA & \textbf{0.992} & 0.940 & 0.811 & 0.569 & 0.582 & \textbf{0.979} & 0.642 & 0.532 & 0.365 & 0.496 & 0.189 & 0.874 & 0.580 & 0.394 & 0.639 \\
 & FGA & \textbf{1.000} & 0.886 & \textbf{0.913} & 0.658 & \textbf{0.978} & \textbf{0.922} & 0.739 & 0.815 & 0.708 & 0.949 & 0.062 & \textbf{0.863} & 0.811 & 0.900 & 0.800 \\
 & FTA & \textbf{0.816} & \textbf{0.784} & \textbf{0.749} & 0.411 & \textbf{0.830} & \textbf{0.828} & 0.567 & \textbf{0.539} & 0.503 & \textbf{0.841} & 0.211 & \textbf{0.695} & 0.543 & 0.688 & 0.643 \\
\multirow{4}{*}{LogBatcher} & GA & 0.997 & \textbf{0.947} & 0.929 & 0.999 & 0.942 & 0.864 & 0.832 & \textbf{0.892} & 0.749 & \textbf{1.000} & \textbf{1.000} & \textbf{0.973} & 0.684 & 0.993 & \textbf{0.914} \\
 & PA & 0.968 & 0.909 & 0.736 & 0.947 & 0.767 & 0.883 & 0.627 & 0.603 & 0.702 & \textbf{0.933} & \textbf{1.000} & 0.684 & 0.420 & 0.827 & 0.786 \\
 & FGA & 0.918 & \textbf{0.903} & 0.870 & \textbf{0.968} & 0.950 & 0.859 & \textbf{0.863} & \textbf{0.845} & 0.909 & \textbf{1.000} & \textbf{1.000} & 0.829 & \textbf{0.829} & \textbf{0.978} & \textbf{0.909} \\
 & FTA & 0.721 & 0.772 & 0.662 & 0.731 & 0.785 & 0.817 & \textbf{0.667} & 0.486 & 0.701 & 0.771 & \textbf{1.000} & 0.596 & \textbf{0.551} & \textbf{0.844} & \textbf{0.722} \\
\multirow{4}{*}{LUNAR} & GA & 0.999 & 0.946 & \textbf{0.938} & 0.916 & 0.992 & \textbf{0.907} & 0.706 & 0.874 & \textbf{0.761} & 0.968 & 0.669 & 0.906 & \textbf{0.860} & 0.993 & 0.888 \\
 & PA & 0.914 & \textbf{0.970} & \textbf{0.897} & \textbf{0.960} & \textbf{0.944} & 0.922 & \textbf{0.742} & \textbf{0.619} & \textbf{0.703} & 0.892 & 0.680 & \textbf{0.947} & \textbf{0.584} & \textbf{0.850} & \textbf{0.830} \\
 & FGA & 0.978 & 0.773 & 0.692 & 0.892 & 0.932 & 0.753 & 0.827 & 0.768 & \textbf{0.911} & 0.566 & 0.775 & 0.853 & 0.827 & 0.885 & 0.816 \\
 & FTA & 0.728 & 0.721 & 0.562 & \textbf{0.904} & 0.731 & 0.814 & 0.608 & 0.506 & \textbf{0.911} & 0.508 & 0.864 & 0.658 & 0.533 & 0.792 & 0.703 \\
\midrule
\multicolumn{17}{l}{\textit{Our measurement}} \\
\multirow{4}{*}{Drain / \tool{} (ours)} & GA & \textbf{1.000} & 0.919 & 0.921 & 0.999 & 0.862 & 0.793 & 0.686 & 0.761 & 0.707 & 0.752 & 0.692 & 0.888 & 0.832 & 0.994 & 0.843 \\
 & PA & 0.727 & 0.407 & 0.541 & 0.621 & 0.312 & 0.721 & 0.111 & 0.357 & 0.586 & 0.029 & 0.688 & 0.394 & 0.216 & 0.843 & 0.468 \\
 & FGA & \textbf{1.000} & 0.624 & 0.785 & 0.935 & 0.010 & 0.309 & 0.778 & 0.229 & 0.872 & 0.007 & 0.206 & 0.861 & 0.237 & 0.904 & 0.554 \\
 & FTA & 0.517 & 0.194 & 0.384 & 0.609 & 0.004 & 0.152 & 0.259 & 0.069 & 0.487 & 0.002 & 0.176 & 0.412 & 0.071 & 0.615 & 0.282 \\
\bottomrule
\end{tabular}
\end{adjustbox}
\end{table*}

The table also shows where Drain stands. Our own run of Drain reproduces the official Drain results
published with Loghub-2.0~\cite{jiang2024loghub2} within \offDrainMaxDiff{} on each of the
\offDrainCells{} system and metric cells. The baseline rows are quoted from CelerLog~\cite{shan2026celerlog},
whose Drain row has the same averages up to \qDrainMaxDiff{} but differs in single PA and FTA cells by
up to \qDrainMaxCellDiff{} (e.g.\ Spark PA), presumably because of a different scorer or annotation
version, so we compare the quoted parsers by their averages only. Among syntax-based parsers it is on par with AEL
(average GA \qAELGA, PA \qAELPA) and Brain (GA \qBrainGA, PA \qBrainPA). LLM-based parsers are
clearly more accurate, e.g.\ LUNAR (PA \qLUNARPA, FTA \qLUNARFTA) and LogBatcher (PA
\qLogBatcherPA, FTA \qLogBatcherFTA), but at a much higher cost per dataset (\S\ref{sec:llm}).
\tool{} is orthogonal to this trade-off, because it makes the Drain family faster without changing its
output.

\begin{tcolorbox}[colback=gray!5!white,colframe=gray!75!black,sharp corners,boxrule=0.4pt]
\small\textbf{Answer to RQ1:} \tool{} preserves Drain's accuracy \emph{exactly}. Its GA, PA, FGA and FTA are identical
to Drain's on all \nSys{} systems, because it reproduces Drain's grouping and templates bit for bit.
\end{tcolorbox}

\subsection{RQ2: Parsing Cost}

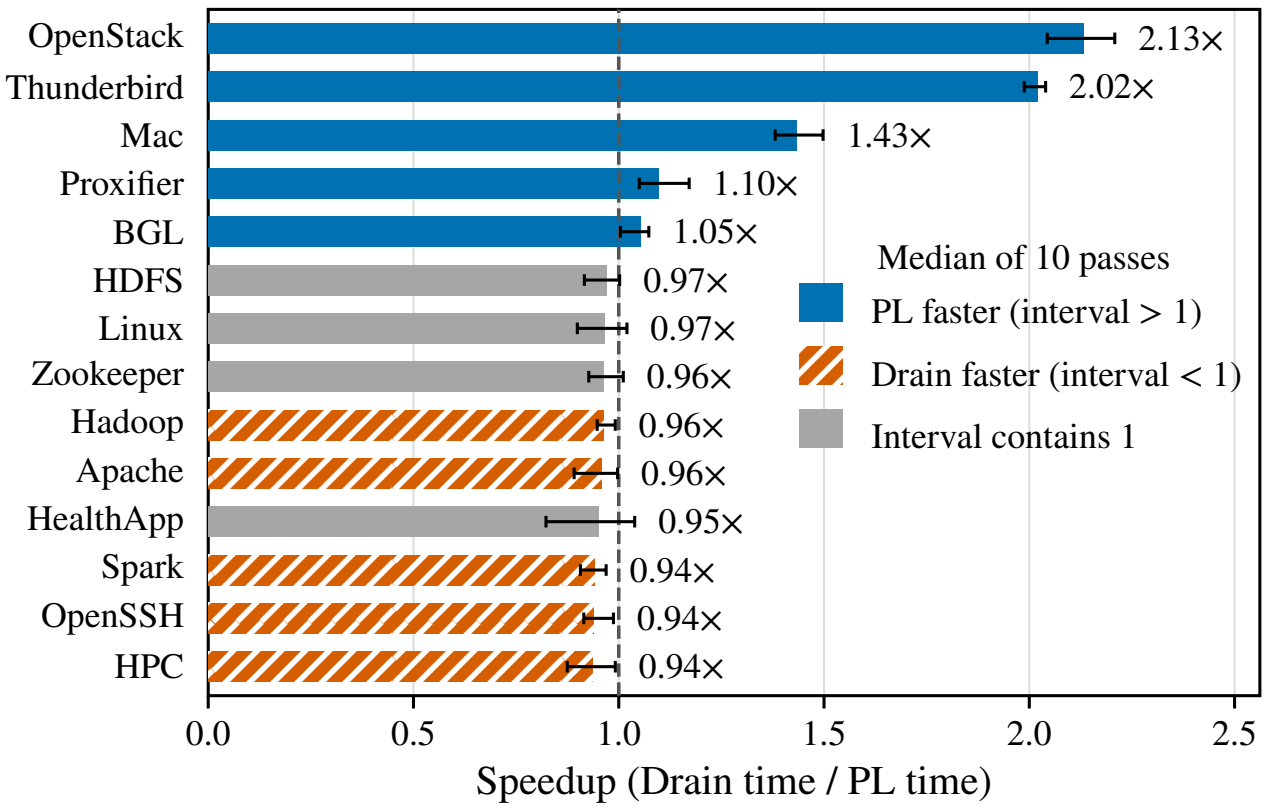
\begin{figure}[pos=t]
\centering
\begin{figfit}{\columnwidth}%
\begin{tikzpicture}
  \begin{axis}[fig axis, width=2.8505in, height=1.8599in,
    xmin=0, xmax=2.5616, ymin=-0.6, ymax=13.6,
    xtick={0,0.5,1,1.5,2,2.5}, xticklabel style={/pgf/number format/.cd, fixed, fixed zerofill, precision=1},
    ytick={0,1,2,3,4,5,6,7,8,9,10,11,12,13}, yticklabels={HPC,OpenSSH,Spark,HealthApp,Apache,Hadoop,Zookeeper,Linux,HDFS,BGL,Proxifier,Mac,Thunderbird,OpenStack},
    ytick style={draw=none}, ymajorgrids=false, xmajorgrids=true,
    xlabel={Speedup (Drain time / PL time)},
    legend style={at={(1,0.5)}, anchor=east, xshift=-2.1pt, yshift=-4pt, name=figSpeedupLeg},
    legend style={row sep=2pt}]
    \path[fig hatched bar] (axis cs:0,-0.32) rectangle (axis cs:0.9375,0.32);
    \path[fig hatched bar] (axis cs:0,0.68) rectangle (axis cs:0.93842,1.32);
    \path[fig hatched bar] (axis cs:0,1.68) rectangle (axis cs:0.94234,2.32);
    \path[fill=figNeutral] (axis cs:0,2.68) rectangle (axis cs:0.95074,3.32);
    \path[fig hatched bar] (axis cs:0,3.68) rectangle (axis cs:0.95787,4.32);
    \path[fig hatched bar] (axis cs:0,4.68) rectangle (axis cs:0.96228,5.32);
    \path[fill=figNeutral] (axis cs:0,5.68) rectangle (axis cs:0.96377,6.32);
    \path[fill=figNeutral] (axis cs:0,6.68) rectangle (axis cs:0.96651,7.32);
    \path[fill=figNeutral] (axis cs:0,7.68) rectangle (axis cs:0.97032,8.32);
    \path[fill=figPL] (axis cs:0,8.68) rectangle (axis cs:1.0534,9.32);
    \path[fill=figPL] (axis cs:0,9.68) rectangle (axis cs:1.0971,10.32);
    \path[fill=figPL] (axis cs:0,10.68) rectangle (axis cs:1.4338,11.32);
    \path[fill=figPL] (axis cs:0,11.68) rectangle (axis cs:2.0195,12.32);
    \path[fill=figPL] (axis cs:0,12.68) rectangle (axis cs:2.1316,13.32);
    \draw[figGrey, line width=0.7bp, dash pattern=on 2.6bp off 1.1bp] (axis cs:1,-0.6) -- (axis cs:1,13.6);
    \draw[black, line width=0.6bp] (axis cs:0.8745,0) -- (axis cs:0.99162,0) (axis cs:0.8745,-0.12) -- (axis cs:0.8745,0.12) (axis cs:0.99162,-0.12) -- (axis cs:0.99162,0.12);
    \node[fig note, anchor=west] at (axis cs:1.0468,0) {0.94$\times$};
    \draw[black, line width=0.6bp] (axis cs:0.91484,1) -- (axis cs:0.98708,1) (axis cs:0.91484,0.88) -- (axis cs:0.91484,1.12) (axis cs:0.98708,0.88) -- (axis cs:0.98708,1.12);
    \node[fig note, anchor=west] at (axis cs:1.0423,1) {0.94$\times$};
    \draw[black, line width=0.6bp] (axis cs:0.90668,2) -- (axis cs:0.96926,2) (axis cs:0.90668,1.88) -- (axis cs:0.90668,2.12) (axis cs:0.96926,1.88) -- (axis cs:0.96926,2.12);
    \node[fig note, anchor=west] at (axis cs:1.0245,2) {0.94$\times$};
    \draw[black, line width=0.6bp] (axis cs:0.82275,3) -- (axis cs:1.0388,3) (axis cs:0.82275,2.88) -- (axis cs:0.82275,3.12) (axis cs:1.0388,2.88) -- (axis cs:1.0388,3.12);
    \node[fig note, anchor=west] at (axis cs:1.094,3) {0.95$\times$};
    \draw[black, line width=0.6bp] (axis cs:0.89125,4) -- (axis cs:0.99717,4) (axis cs:0.89125,3.88) -- (axis cs:0.89125,4.12) (axis cs:0.99717,3.88) -- (axis cs:0.99717,4.12);
    \node[fig note, anchor=west] at (axis cs:1.0524,4) {0.96$\times$};
    \draw[black, line width=0.6bp] (axis cs:0.9474,5) -- (axis cs:0.99151,5) (axis cs:0.9474,4.88) -- (axis cs:0.9474,5.12) (axis cs:0.99151,4.88) -- (axis cs:0.99151,5.12);
    \node[fig note, anchor=west] at (axis cs:1.0467,5) {0.96$\times$};
    \draw[black, line width=0.6bp] (axis cs:0.92692,6) -- (axis cs:1.0111,6) (axis cs:0.92692,5.88) -- (axis cs:0.92692,6.12) (axis cs:1.0111,5.88) -- (axis cs:1.0111,6.12);
    \node[fig note, anchor=west] at (axis cs:1.0663,6) {0.96$\times$};
    \draw[black, line width=0.6bp] (axis cs:0.89908,7) -- (axis cs:1.02,7) (axis cs:0.89908,6.88) -- (axis cs:0.89908,7.12) (axis cs:1.02,6.88) -- (axis cs:1.02,7.12);
    \node[fig note, anchor=west] at (axis cs:1.0752,7) {0.97$\times$};
    \draw[black, line width=0.6bp] (axis cs:0.91628,8) -- (axis cs:1.0022,8) (axis cs:0.91628,7.88) -- (axis cs:0.91628,8.12) (axis cs:1.0022,7.88) -- (axis cs:1.0022,8.12);
    \node[fig note, anchor=west] at (axis cs:1.0574,8) {0.97$\times$};
    \draw[black, line width=0.6bp] (axis cs:1.0042,9) -- (axis cs:1.0733,9) (axis cs:1.0042,8.88) -- (axis cs:1.0042,9.12) (axis cs:1.0733,8.88) -- (axis cs:1.0733,9.12);
    \node[fig note, anchor=west] at (axis cs:1.1285,9) {1.05$\times$};
    \draw[black, line width=0.6bp] (axis cs:1.05,10) -- (axis cs:1.1715,10) (axis cs:1.05,9.88) -- (axis cs:1.05,10.12) (axis cs:1.1715,9.88) -- (axis cs:1.1715,10.12);
    \node[fig note, anchor=west] at (axis cs:1.2267,10) {1.10$\times$};
    \draw[black, line width=0.6bp] (axis cs:1.381,11) -- (axis cs:1.4977,11) (axis cs:1.381,10.88) -- (axis cs:1.381,11.12) (axis cs:1.4977,10.88) -- (axis cs:1.4977,11.12);
    \node[fig note, anchor=west] at (axis cs:1.5529,11) {1.43$\times$};
    \draw[black, line width=0.6bp] (axis cs:1.9876,12) -- (axis cs:2.0398,12) (axis cs:1.9876,11.88) -- (axis cs:1.9876,12.12) (axis cs:2.0398,11.88) -- (axis cs:2.0398,12.12);
    \node[fig note, anchor=west] at (axis cs:2.095,12) {2.02$\times$};
    \draw[black, line width=0.6bp] (axis cs:2.0438,13) -- (axis cs:2.2082,13) (axis cs:2.0438,12.88) -- (axis cs:2.0438,13.12) (axis cs:2.2082,12.88) -- (axis cs:2.2082,13.12);
    \node[fig note, anchor=west] at (axis cs:2.2634,13) {2.13$\times$};
    \addlegendimage{fig patch={fill=figPL}, fig handle=8.4bp, fig handle mid=4.2bp, fig textpad=4.4bp}\addlegendentry{PL faster (interval \textgreater\ 1)}
    \addlegendimage{fig patch={fig hatched bar}, fig handle=8.4bp, fig handle mid=4.2bp, fig textpad=4.4bp}\addlegendentry{Drain faster (interval \textless\ 1)}
    \addlegendimage{fig patch={fill=figNeutral}, fig handle=8.4bp, fig handle mid=4.2bp, fig textpad=4.4bp}\addlegendentry{Interval contains 1}
  \end{axis}
  \node[anchor=south, inner sep=0pt, font=\scriptsize] at ([yshift=1pt]figSpeedupLeg.north) {Median of 10 passes};
\end{tikzpicture}
\end{figfit}%

\caption{Per-system speedup of \tool{} over Drain under the LogPub setting (median of \lpPasses{} passes). Whiskers show the 95\,\% bootstrap interval; gray bars are systems
whose interval contains 1.}
\label{fig:speedup}
\end{figure}

Table~\ref{tab:time} compares the parse time of Drain and \tool{} under the standard LogPub settings.
Here Drain's tuned masks keep most leaves small, which is the setting most favorable to Drain and the
least favorable to any accelerator. On these small-leaf systems \tool{} stays close to Drain. The worst case is \lpWorstSpeedup$\times$
on \lpWorstSys{}, about \lpWorstOverheadPct\,\% slower in median. Nearly all of its messages land in leaves of at most
$\sigma$ groups, so \tool{} runs Drain's own scan there, and the 95\,\% bootstrap interval of its speedup over
the \lpPasses{} passes (\lpWorstCiLo--\lpWorstCiHi) excludes 1. It is therefore a real, if small, cost of
the extra check that \tool{} makes for every message before it falls back to the scan. Over all systems,
this interval lies above 1 on \lpCiFaster{}, below 1 on \lpCiSlower{}, and contains 1 on \lpCiEqual{}
systems (Table~\ref{tab:time}, Fig.~\ref{fig:speedup}). On the systems where a leaf does grow, \tool{} is
markedly faster, reaching \lpMacSpeedup$\times$ on Mac, \lpThunderbirdSpeedup$\times$ on Thunderbird
(\lpThunderbirdRef\,s $\rightarrow$ \lpThunderbirdPg\,s), and \lpBestSpeedup$\times$ on \lpBestSys{}
(\lpOpenStackRef\,s $\rightarrow$ \lpOpenStackPg\,s). All times come from one machine running CPython.
Over all \nSys{} systems the total parse time drops from \lpTotalRef\,s to \lpTotalPg\,s
(\lpTotalSpeedup$\times$); Thunderbird alone accounts for \lpThunderbirdSavedPct\,\% of the time saved. For
the reference Drain, \tool{} therefore costs little when leaves stay small and pays off when a leaf grows.
RQ3 shows the extreme case, in which Drain does not finish within its budget.
Its index also costs little memory. Peak memory exceeded Drain's by at most \memMaxDiff\,GB on any
system, and the full HDFS and Spark runs peaked at \memHDFS\,GB and \memSpark\,GB. Across the LogPub
runs, \pathSmallPct\,\% of the decisions used Drain's own scan of a small leaf, \pathFilterPct\,\% took the
filter path, and \pathFullPct\,\% fell back to the full scan through the cost gate.

\begin{table}[t]
\footnotesize
\centering
\caption{Parsing cost under the LogPub settings. Median wall-clock parse time (s) of Drain and the pigeonhole leaf match PL (ours), and the per-system speedup. Output is identical on every system (Table~\ref{tab:effectiveness}). leaf$_{\max}$ is the largest leaf PL/Drain built. 95\,\% CI is a bootstrap interval of the speedup over the ten passes; an interval that contains 1 is not a measurable difference.}
\label{tab:time}
\setlength{\tabcolsep}{2.5pt}
\begin{tabular}{lrrrrr}
\toprule
\textbf{Dataset} & \textbf{leaf$_{\max}$} & \textbf{Drain (s)} & \textbf{PL (s)} & \textbf{Speedup} & \textbf{95\,\% CI} \\
\midrule
Apache & 3 & 0.17 & 0.18 & 0.96$\times$ & 0.891--0.997 \\
BGL & 84 & 16.38 & 15.55 & 1.05$\times$ & 1.004--1.073 \\
Hadoop & 27 & 0.80 & 0.83 & 0.96$\times$ & 0.947--0.992 \\
HDFS & 2 & 46.32 & 47.74 & 0.97$\times$ & 0.916--1.002 \\
HealthApp & 2 & 0.41 & 0.44 & 0.95$\times$ & 0.823--1.039 \\
HPC & 20 & 1.12 & 1.19 & 0.94$\times$ & 0.874--0.992 \\
Linux & 6 & 0.10 & 0.10 & 0.97$\times$ & 0.899--1.020 \\
Mac & 1,283 & 0.96 & 0.67 & 1.43$\times$ & 1.381--1.498 \\
OpenSSH & 2 & 3.44 & 3.67 & 0.94$\times$ & 0.915--0.987 \\
OpenStack & 3,933 & 11.85 & 5.56 & 2.13$\times$ & 2.044--2.208 \\
Proxifier & 37 & 0.15 & 0.14 & 1.10$\times$ & 1.050--1.172 \\
Spark & 3 & 38.48 & 40.83 & 0.94$\times$ & 0.907--0.969 \\
Thunderbird & 6,186 & 186.99 & 92.59 & 2.02$\times$ & 1.988--2.040 \\
Zookeeper & 1 & 0.27 & 0.28 & 0.96$\times$ & 0.927--1.011 \\
\midrule
\textbf{Total} & -- & 307.5 & 209.8 & 1.47$\times$ & -- \\
\bottomrule
\end{tabular}
\end{table}

\begin{tcolorbox}[colback=gray!5!white,colframe=gray!75!black,sharp corners,boxrule=0.4pt]
\small\textbf{Answer to RQ2:} Under standard settings \tool{} is at most \lpWorstOverheadPct\,\% slower than Drain in median on small-leaf systems and is up to \lpBestSpeedup$\times$ faster where a leaf grows, cutting total parse
time by \lpTotalSpeedup$\times$ with identical output.
\end{tcolorbox}

\subsection{RQ3: Scalability on Identifier-Heavy Leaves}
\label{sec:rq3}

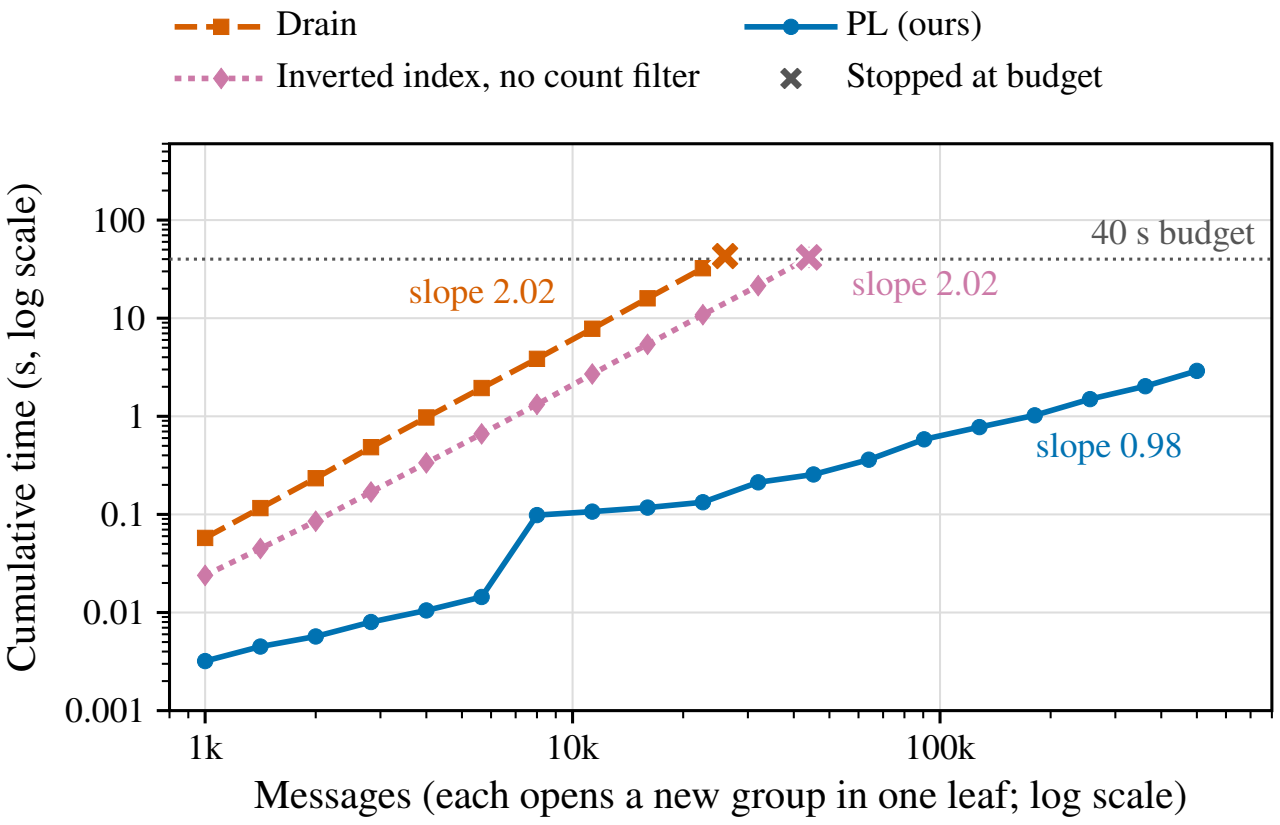
\begin{figure}[pos=t]
\centering
\begin{figfit}{\columnwidth}%
\begin{tikzpicture}
  \begin{axis}[fig axis, xmode=log, ymode=log, width=2.9932in, height=1.5390in,
    xmin=800, xmax=800000, ymin=0.001, ymax=600,
    xtick={1000,10000,100000}, xticklabels={1k,10k,100k},
    ytick={0.001,0.01,0.1,1,10,100}, yticklabels={0.001,0.01,0.1,1,10,100},
    minor xtick={800,900,2000,3000,4000,5000,6000,7000,8000,9000,20000,30000,40000,50000,60000,70000,80000,90000,200000,300000,400000,500000,600000,700000,800000}, minor ytick={0.002,0.003,0.004,0.005,0.006,0.007,0.008,0.009,0.02,0.03,0.04,0.05,0.06,0.07,0.08,0.09,0.2,0.3,0.4,0.5,0.6,0.7,0.8,0.9,2,3,4,5,6,7,8,9,20,30,40,50,60,70,80,90,200,300,400,500,600},
    xlabel={Messages (each opens a new group in one leaf; log scale)}, ylabel={Cumulative time (s, log scale)},
    legend to name=figLegScaling, legend columns=2]
    \draw[fig budget] (axis cs:800,40) -- (axis cs:800000,40);
    \addplot[fig drain, forget plot] coordinates {
      (1000,0.0576) (1414,0.116) (2000,0.2338) (2828,0.4846) (4000,0.9732) (5656,1.9422)
      (8000,3.854) (11313,7.8105) (16000,15.947) (22627,32.325) (26000,43.009)};
    \addplot[fig base, forget plot] coordinates {
      (1000,0.0239) (1414,0.0449) (2000,0.0852) (2828,0.1692) (4000,0.3351) (5656,0.662)
      (8000,1.3218) (11313,2.6988) (16000,5.4125) (22627,10.848) (32000,21.456) (44000,41.711)};
    \addplot[fig pl, forget plot] coordinates {
      (1000,0.0032) (1414,0.0045) (2000,0.0057) (2828,0.008) (4000,0.0105) (5656,0.0144)
      (8000,0.0984) (11313,0.1068) (16000,0.1174) (22627,0.1331) (32000,0.2123) (45254,0.2554)
      (64000,0.3613) (90509,0.5824) (128000,0.7762) (181019,1.0231) (256000,1.4968) (362038,2.0259)
      (500000,2.9043)};
    \addplot[fig stop={figDrain}] coordinates {(26000,43.009)};
    \addplot[fig stop={figBase}] coordinates {(44000,41.711)};
    \node[fig note, text=figGrey, anchor=south east] at (axis cs:725000,46) {40 s budget};
    \node[fig note, text=figDrain, anchor=south east] at (axis cs:9050.4,11.716) {slope 2.02};
    \node[fig note, text=figBase, anchor=north west] at (axis cs:57200,31.283) {slope 2.02};
    \node[fig note, text=figPL, anchor=north east] at (axis cs:460000,0.69703) {slope 0.98};
    \addlegendimage{fig drain}\addlegendentry{Drain}
    \addlegendimage{fig pl}\addlegendentry{PL (ours)}
    \addlegendimage{fig base}\addlegendentry{Inverted index, no count filter}
    \addlegendimage{fig stop legend}\addlegendentry{Stopped at budget}
  \end{axis}
  \node[anchor=south, inner sep=0pt] at ($(current bounding box.north west)!0.5!(current bounding box.north east)+(0,8pt)$) {\pgfplotslegendfromname{figLegScaling}};
\end{tikzpicture}
\end{figfit}%

\caption{Leaf-match scaling on a synthetic unique-identifier stream (log-log; a cross marks where a run stopped at its budget, which is checked every 1,000 messages). Drain's scan is quadratic (slope \slopeDrainRef{}), and so is an
inverted index without the count filter (slope \slopeCfRef{}); \tool{} is near-linear (slope
\slopeDrainPg{}).}
\label{fig:scaling}
\end{figure}

This is where \tool{} matters. Table~\ref{tab:stress} shows the identifier-heavy stress setting, in
which an unmasked identifier makes a single leaf grow to tens or hundreds of thousands of groups
(\stHDFSLeafMax{} on HDFS, \stSparkLeafMax{} on Spark, \stBGLLeafMax{} on BGL). Drain's scan, which grows quadratically with the leaf (Fig.~\ref{fig:scaling}), cannot keep up. Within its budget of 600\,s it processes only \stHDFSDrainPct\,\% of HDFS,
\stSparkDrainPct\,\% of Spark and \stBGLDrainPct\,\% of BGL, so it \emph{does not finish} within the budget. \tool{} groups the \emph{entire} logs in
\stHDFSPgSec\,s (HDFS), \stSparkPgSec\,s (Spark) and \stBGLPgSec\,s (BGL), and its output is
identical to Drain's on every line Drain managed to process. Runs that Drain could not finish within ten minutes take \tool{} a few minutes, with no change in the grouping. In terms of resources, each line that \tool{} decides from an empty candidate list avoids a full leaf scan and the CPU time it would cost. On HDFS and Spark, \stHDFSFilterPct\,\% and \stSparkFilterPct\,\% of the decisions took the filter path (\stHDFSEmptyPct\,\% and \stSparkEmptyPct\,\% with an empty candidate list), at most \stSparkFullPct\,\% fell back to the full scan, and the rest landed in small leaves.

\begin{table}[t]
\footnotesize
\centering
\caption{Identifier-heavy stress setting (masks off, $st{=}0.7$), one run per system. Drain had a budget of 600\,s, checked every 16{,}384 lines, and was stopped at the first check after it (column Drain) with the share of lines in column Done; PL parsed the full log. Group ids are identical on every compared line.}
\label{tab:stress}
\setlength{\tabcolsep}{3pt}
\begin{tabular*}{\columnwidth}{@{\extracolsep{\fill}}lrrrrr@{}}
\toprule
\textbf{Dataset} & \textbf{leaf$_{\max}$} & \textbf{\# Logs} & \textbf{Drain (s)} & \textbf{Done} & \textbf{PL (s)} \\
\midrule
BGL & 65,536 & 4,631,261 & $>$640 & 18\,\% & 19.2 \\
HDFS & 466,647 & 11,167,740 & $>$615 & 14\,\% & 129.1 \\
Spark & 412,108 & 16,075,117 & $>$606 & 10\,\% & 329.4 \\
\bottomrule
\end{tabular*}
\end{table}

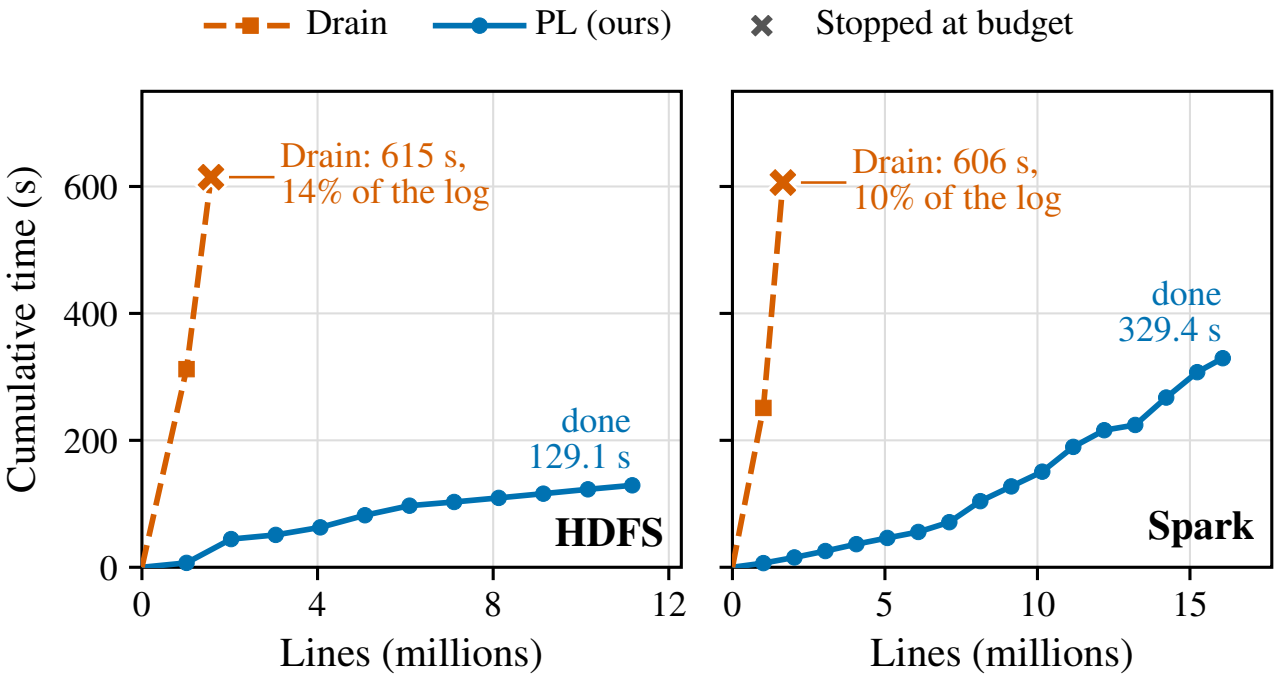
\begin{figure}[pos=t]
\centering
\begin{figfit}{\columnwidth}%
\begin{tikzpicture}
  \begin{groupplot}[fig axis, group style={group size=2 by 1, horizontal sep=0.138in, y descriptions at=edge left}, width=1.4562in, height=1.2848in,
    ymin=0, ymax=749.94, ytick={0,200,400,600},
    xlabel={Lines (millions)}, yticklabel style={/pgf/number format/fixed}]
  \nextgroupplot[xmin=0, xmax=12.285, xtick={0,4,8,12}, ylabel={Cumulative time (s)}, legend to name=figLegCurves, legend columns=3]
    \addplot[fig pl, forget plot, mark indices={2,...,12}] coordinates {
      (0,0) (1.0158,6.92) (2.0316,44.427) (3.0474,51.012) (4.0632,62.879) (5.079,81.978)
      (6.0948,97.05) (7.1107,102.88) (8.1265,109.32) (9.1423,115.98) (10.158,122.82) (11.168,129.14)};
    \addplot[fig drain, forget plot, mark indices={2,...,3}] coordinates {
      (0,0) (1.0158,312.18) (1.5729,614.7)};
    \addplot[fig stop={figDrain}] coordinates {(1.5729,614.7)};
    \node[fig notes=right, text=figPL, anchor=south east] at (axis cs:11.168,153.73) {done\\129.1 s};
    \node[fig notes=left, text=figDrain, anchor=west] (dnote0) at (axis cs:3.1363,614.7) {Drain: 615 s,\\14\% of the log};
    \draw[figDrain, line width=0.5bp, shorten <=1bp, shorten >=3.5bp] (dnote0.west) -- (axis cs:1.5729,614.7);
    \node[anchor=south east, inner sep=0pt, font=\footnotesize\bfseries] at (rel axis cs:0.97,0.04) {HDFS};
    \addlegendimage{fig drain}\addlegendentry{Drain}
    \addlegendimage{fig pl}\addlegendentry{PL (ours)}
    \addlegendimage{fig stop legend}\addlegendentry{Stopped at budget}
  \nextgroupplot[xmin=0, xmax=17.683, xtick={0,5,10,15}]
    \addplot[fig pl, forget plot, mark indices={2,...,17}] coordinates {
      (0,0) (1.0158,6.558) (2.0316,15.493) (3.0474,25.588) (4.0632,36.413) (5.079,46.221)
      (6.0948,55.651) (7.1107,71.031) (8.1265,104.17) (9.1423,127.42) (10.158,150.64) (11.174,189.69)
      (12.19,215.95) (13.206,224.23) (14.221,267.43) (15.237,307.41) (16.075,329.42)};
    \addplot[fig drain, forget plot, mark indices={2,...,3}] coordinates {
      (0,0) (1.0158,251.08) (1.6548,606.21)};
    \addplot[fig stop={figDrain}] coordinates {(1.6548,606.21)};
    \node[fig notes=right, text=figPL, anchor=south east] at (axis cs:16.075,354.01) {done\\329.4 s};
    \node[fig notes=left, text=figDrain, anchor=west] (dnote1) at (axis cs:3.9053,606.21) {Drain: 606 s,\\10\% of the log};
    \draw[figDrain, line width=0.5bp, shorten <=1bp, shorten >=3.5bp] (dnote1.west) -- (axis cs:1.6548,606.21);
    \node[anchor=south east, inner sep=0pt, font=\footnotesize\bfseries] at (rel axis cs:0.97,0.04) {Spark};
  \end{groupplot}
  \node[anchor=south, inner sep=0pt] at ($(current bounding box.north west)!0.5!(current bounding box.north east)+(0,8pt)$) {\pgfplotslegendfromname{figLegCurves}};
\end{tikzpicture}
\end{figfit}%

\caption{Cumulative parse time on the full HDFS and Spark logs in the stress setting. Drain stopped
at its budget after \stHDFSDrainPct\,\% and \stSparkDrainPct\,\% of the lines, while \tool{}
finished in \stHDFSPgSec\,s and \stSparkPgSec\,s with identical groups on the shared prefix.}
\label{fig:curves}
\end{figure}

Figure~\ref{fig:scaling} isolates the leaf match on a synthetic stream of \scalN{} messages in which
every line carries a fresh unique identifier, so every line opens a group in a shared leaf. Fitting a
least-squares line to the cumulative time in log-log space over the last factor of ten of each curve,
which for Drain ends at its budget (at least \slopeFitPts{} checkpoints per curve, $R^2\ge\slopeRtwoMin$
for all three fitted curves; messages \scDrainFitLo--\scDrainFitHi{} for Drain and \scPgFitLo--\scPgFitHi{}
for \tool{}), Drain's scan grows with a log-log slope of
\slopeDrainRef{} (quadratic), while \tool{} grows with slope \slopeDrainPg{} (near-linear)\scalRepText. The
inverted-index baseline without the count filter stays quadratic (slope \slopeCfRef{}), which confirms that the blow-up is removed by the \emph{filter}, which scores only the shortest
lists, and not by indexing alone. Figure~\ref{fig:curves} shows the same effect on the real HDFS and Spark logs. Drain's cumulative-time curve bends upward as the big leaf fills and stops at its budget, while \tool{} finishes both logs; its Spark curve steepens somewhat late in the log but stays far below Drain.

\textbf{Intermediate selectivity.} Fresh identifiers are the best case for the filter, because their
index lists are empty. To measure the cases in between, we generated streams of one event whose eight
variable positions each draw from $V$ values, so that lists are neither empty nor the whole leaf
(\selN{} messages per run, $st{=}0.7$). \tool{} was faster than Drain by \selSpeedEight$\times$ for $V{=}8$,
\selSpeedSixteen$\times$ for $V{=}16$ (scoring \selWorkSixteen\,\% of the groups Drain compares),
\selSpeedSixtyFour$\times$ for $V{=}64$ and \selSpeedFourK$\times$ for $V{=}4096$, with identical output in
\selAllIdentical{} runs. Its own time, however, still grew quadratically for $8\le V\le256$ (log-log
slopes \selSlopeMin--\selSlopeMax{} over up to \selPgN{} messages or 25\,s, single runs), because the candidate
lists grow with the leaf; only with unique values was it near-linear (\selSlopeUnique). With very few
values ($V\le4$) the templates generalize, the cost gate falls back to the scan, and both take the
same time. \tool{} thus removes the quadratic growth only for identifiers that are new, and otherwise
lowers its constant.

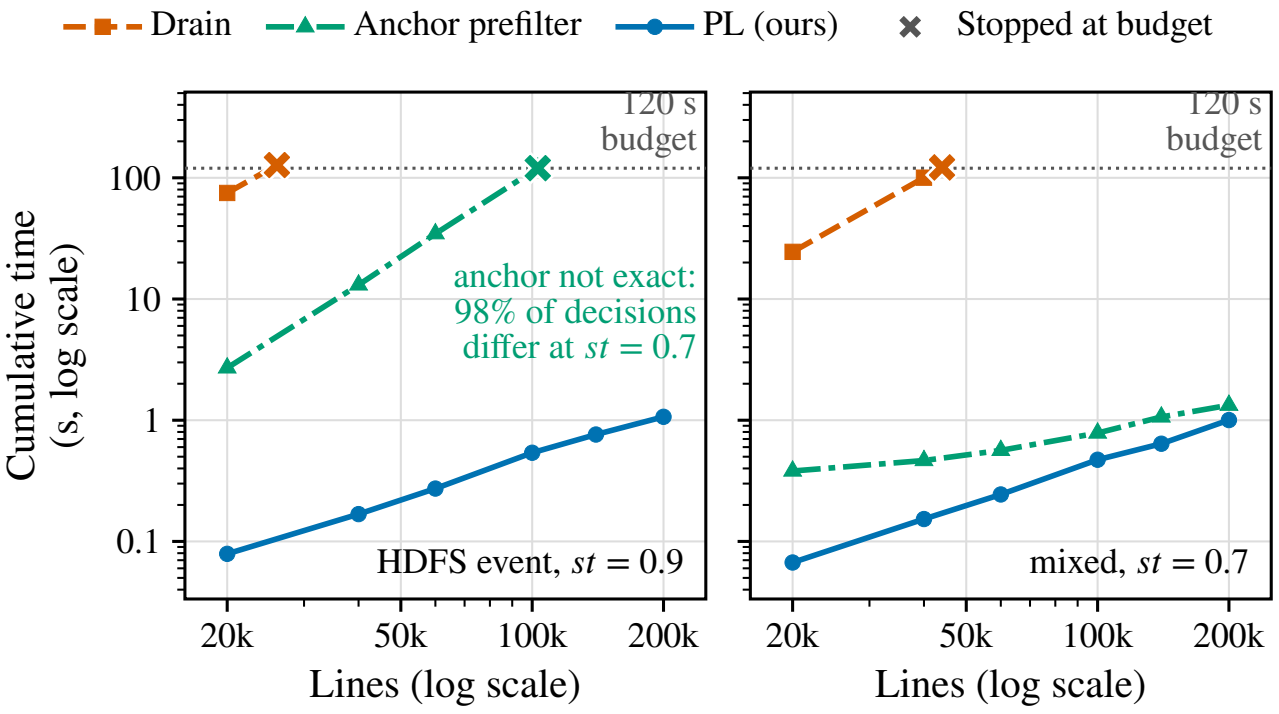
\begin{figure}[pos=t]
\centering
\begin{figfit}{\columnwidth}%
\begin{tikzpicture}
  \begin{groupplot}[fig axis, xmode=log, ymode=log, group style={group size=2 by 1, horizontal sep=0.121in, y descriptions at=edge left}, width=1.4155in, height=1.3773in,
    xmin=16000, xmax=250000, ymin=0.0335, ymax=509.75,
    xtick={20000,50000,100000,200000}, xticklabels={20k,50k,100k,200k},
    ytick={0.1,1,10,100}, yticklabels={0.1,1,10,100},
    minor xtick={30000,40000,60000,70000,80000,90000}, minor ytick={0.04,0.05,0.06,0.07,0.08,0.09,0.2,0.3,0.4,0.5,0.6,0.7,0.8,0.9,2,3,4,5,6,7,8,9,20,30,40,50,60,70,80,90,200,300,400,500},
    xlabel={Lines (log scale)}]
  \nextgroupplot[ylabel={Cumulative time\\(s, log scale)}, ylabel style={align=center, execute at begin node={\setlength{\baselineskip}{8.4bp}}}, legend to name=figLegAnchor, legend columns=4, legend style={/tikz/every even column/.append style={column sep=4.9pt}}]
    \draw[fig budget] (axis cs:16000,120) -- (axis cs:250000,120);
    \addplot[fig drain, forget plot] coordinates {
      (20000,75.012) (26000,127.44)};
    \addplot[fig anchor, forget plot] coordinates {
      (20000,2.702) (40000,13.07) (60000,34.573) (100000,112.49) (103000,120.17)};
    \addplot[fig pl, forget plot] coordinates {
      (20000,0.079) (40000,0.168) (60000,0.273) (100000,0.539) (140000,0.762) (200000,1.067)};
    \addplot[fig stop={figDrain}] coordinates {(26000,127.44)};
    \addplot[fig stop={figAnchor}] coordinates {(103000,120.17)};
    \node[fig note, anchor=south east] at (rel axis cs:0.96,0.04) {HDFS event, $st$ = 0.9};
    \node[fig notes=right, text=figAnchor, anchor=east] at (axis cs:240000,8) {anchor not exact:\\98\% of decisions\\differ at $st$ = 0.7};
    \node[fig notes=right, text=figGrey, anchor=south east] at (axis cs:240000,144) {120 s\\budget};
    \addlegendimage{fig drain, fig handle=15.4bp, fig handle mid=7.7bp}\addlegendentry{Drain}
    \addlegendimage{fig anchor, fig handle=15.4bp, fig handle mid=7.7bp}\addlegendentry{Anchor prefilter}
    \addlegendimage{fig pl, fig handle=15.4bp, fig handle mid=7.7bp}\addlegendentry{PL (ours)}
    \addlegendimage{fig stop legend, fig handle=15.4bp, fig handle mid=7.7bp}\addlegendentry{Stopped at budget}
  \nextgroupplot[]
    \draw[fig budget] (axis cs:16000,120) -- (axis cs:250000,120);
    \addplot[fig drain, forget plot] coordinates {
      (20000,24.501) (40000,100.28) (44000,121.84)};
    \addplot[fig anchor, forget plot] coordinates {
      (20000,0.381) (40000,0.465) (60000,0.564) (100000,0.784) (140000,1.064) (200000,1.33)};
    \addplot[fig pl, forget plot] coordinates {
      (20000,0.067) (40000,0.153) (60000,0.244) (100000,0.472) (140000,0.64) (200000,1.003)};
    \addplot[fig stop={figDrain}] coordinates {(44000,121.84)};
    \node[fig note, anchor=south east] at (rel axis cs:0.96,0.04) {mixed, $st$ = 0.7};
    \node[fig notes=right, text=figGrey, anchor=south east] at (axis cs:240000,144) {120 s\\budget};
  \end{groupplot}
  \node[anchor=south, inner sep=0pt] at ($(current bounding box.north west)!0.5!(current bounding box.north east)+(0,8pt)$) {\pgfplotslegendfromname{figLegAnchor}};
\end{tikzpicture}
\end{figfit}%

\caption{Drain, an anchor prefilter in the style of Axiom's Drain3, and \tool{} on two synthetic
identifier-heavy streams of \anN{} messages (log-log; a cross marks a run that stopped at its budget, which is checked every 1,000 lines). Left, the HDFS event with $st{=}\anHdfsSt$; right, a mixed stream with $st{=}\anMixedSt$. The
anchor prefilter helps only when the identifier is the first or last token. The ``not exact'' note
refers to a separate run of the HDFS event with $st{=}0.7$.}
\label{fig:anchor}
\end{figure}

\textbf{Comparison with an anchor prefilter.} To compare with the closest engineering prior
work~\cite{axiomdrain3}, we added an anchor prefilter in the style of Axiom's Drain3 to the same reference Drain (Fig.~\ref{fig:anchor}). It compares a message only with the groups whose first and last literal template tokens equal the message's tokens at those positions. Unlike Axiom's matcher, which is built after training, our version re-indexes a group whenever its template changes, so it works online and is, if anything, favored by this setup. Each method ran \anRepeats{} times on each stream; we report the median run, and the final times of the three runs differed by at most \anSpreadMax\,\% of the median, so we read the sub-second differences between the anchor prefilter and \tool{} as equal. On a stream of \anN{} messages whose
identifier is the first or the last token, it comes close to \tool{} (\anMixedAnchorSec\,s against
\anMixedPlSec\,s). On a synthetic stream of the real HDFS event \texttt{Received block <*> of size <*> from <*>}, whose
identifier sits in the middle, many messages share both anchors, so the prefilter is quadratic like
Drain (slope \anHdfsAnchorSlope{}; \anHdfsAnchorLines{} lines in \anHdfsAnchorSec\,s, $st{=}\anHdfsSt$),
while \tool{} parses all \anHdfsPlLines{} lines in \anHdfsPlSec\,s. The prefilter is also not exact.
With $st{=}0.7$ it insists that the address matches before Drain would turn it into \texttt{<*>},
and it changes \anExMismatch{} of \anExN{} decisions (\anExGroups{} groups instead of Drain's
\anExDrainGroups{}). \tool{} matched Drain on every line of these runs.

\begin{tcolorbox}[colback=gray!5!white,colframe=gray!75!black,sharp corners,boxrule=0.4pt]
\small\textbf{Answer to RQ3:} On leaves that fill with fresh identifiers, \tool{} turns Drain's quadratic
scan, which does not finish within its budget, into a near-linear one (slope \slopeDrainRef{} $\rightarrow$ \slopeDrainPg),
grouping HDFS and Spark in \stHDFSPgSec\,s and \stSparkPgSec\,s with identical output. When values repeat,
it stays faster by a constant factor but grows quadratically.
\end{tcolorbox}

\subsection{RQ4: Exactness and Sensitivity}
\label{sec:rq4}

\textbf{Exactness across configurations.} Theorem~\ref{thm:exact} proves that \tool{} returns exactly Drain's result;
we also test it empirically. Beyond the \nSys{} real systems (where ids and templates match Drain
exactly, Tables~\ref{tab:effectiveness}--\ref{tab:stress}), we ran a randomized differential test (seed 11).
Each of 400 synthetic logs (50 to 1{,}500 lines from 1 to 8 prototypes of 1 to 9 tokens over a small
vocabulary, so that ties and shared tokens are frequent, with digit tokens, pre-masked \texttt{<*>} tokens and
fresh values) was parsed under 12 thresholds from 0.1 to 1.0, giving \diffConfigs{} configurations,
each with a random tree depth (3 to 7), \texttt{maxChild} (2 to 100), mask set, and either the default
$(\sigma,\gamma)$ or the filter forced on for every leaf. \tool{} and unchanged Drain ran as separate
instances, and we compared the group id of every line and the final templates. Across \diffDecisionsM\,M
decisions (\diffFilterM\,M of which took the filter path) there were \diffMismatch{} mismatches. In
addition, \bndCases{} hand-built streams exercise each return path and tie case of Algorithm~\ref{alg:pl}
($m\le0$, $m{=}1$, a similarity exactly equal to $st$, all selected lists empty, ties in similarity and in
the number of \texttt{<*>}, stale index entries, pre-masked tokens, digit routing and one-token messages),
each with the filter forced on and with the default knobs; all \bndRuns{} runs matched Drain. The tests
check the implementation; the proof covers all inputs.

\textbf{Sensitivity to the speed knobs.} \tool{} has two parameters that affect only speed. The
small-leaf cutoff $\sigma$ sets the leaf size below which it scans directly, and the cost-gate ratio
$\gamma$ sets how long the selected lists may be before it falls back to the scan. Both only choose
between two exact procedures, so they cannot change the output. To measure their effect on speed, we
swept them on a synthetic leaf with 16 values per position. All \sensN{} settings gave identical
output, and every setting with $\gamma\ge0.25$ took \sensMin--\sensMax\,s. Only $\gamma=0.125$, which
forces the fall-back almost always, was slower (\sensLowGamma\,s). The default
$(\sigma,\gamma)=(16,0.5)$, used throughout, lies in the flat region.

\begin{figure}[pos=t]
\centering
\begin{figfit}{\columnwidth}%
\begin{tikzpicture}
  \definecolor{figSGA}{HTML}{F2F2F2}
  \definecolor{figSGB}{HTML}{333333}
  \definecolor{figSGC}{HTML}{0072B2}
  \definecolor{figSGD}{HTML}{4095C5}
  \definecolor{figSGE}{HTML}{0E7AB6}
  \definecolor{figSGF}{HTML}{4A9BC8}
  \definecolor{figSGG}{HTML}{2888BE}
  \definecolor{figSGH}{HTML}{5EA6CE}
  \definecolor{figSGI}{HTML}{BBBBBB}
  \definecolor{figSGJ}{HTML}{9CC3E0}
  \begin{axis}[fig axis, width=3.1519in, height=1.0656in,
    xmin=-0.5, xmax=2.5, ymin=-0.5, ymax=2.5,
    xtick={0,1,2}, xticklabels={0,0.5,0.9},
    ytick={0,1,2}, yticklabels={0.5,0.7,0.9},
    axis line style={draw=none}, major tick length=0pt, grid=none,
    xtick pos=lower, ytick pos=left, xticklabel style={yshift=-1pt},
    xlabel={Fraction of lines reusing an earlier identifier}, ylabel={Threshold $st$},
    legend to name=figLegStress, legend columns=1, legend cell align=left,
    legend style={row sep=0pt}]
    \path[fill=figSGA, draw=white, line width=1.5bp] (axis cs:-0.5,-0.5) rectangle (axis cs:0.5,0.5);
    \node[inner sep=0pt, font=\footnotesize, text=figSGB] at (axis cs:0,0.12) {0.87$\times$};
    \node[fig note, text=figGrey] at (axis cs:0,-0.22) {0.054 s / 0.062 s};
    \path[fill=figSGA, draw=white, line width=1.5bp] (axis cs:0.5,-0.5) rectangle (axis cs:1.5,0.5);
    \node[inner sep=0pt, font=\footnotesize, text=figSGB] at (axis cs:1,0.12) {0.90$\times$};
    \node[fig note, text=figGrey] at (axis cs:1,-0.22) {0.055 s / 0.061 s};
    \path[fill=figSGA, draw=white, line width=1.5bp] (axis cs:1.5,-0.5) rectangle (axis cs:2.5,0.5);
    \node[inner sep=0pt, font=\footnotesize, text=figSGB] at (axis cs:2,0.12) {0.89$\times$};
    \node[fig note, text=figGrey] at (axis cs:2,-0.22) {0.057 s / 0.064 s};
    \path[fill=figSGA, draw=white, line width=1.5bp] (axis cs:-0.5,0.5) rectangle (axis cs:0.5,1.5);
    \node[inner sep=0pt, font=\footnotesize, text=figSGB] at (axis cs:0,1.12) {0.90$\times$};
    \node[fig note, text=figGrey] at (axis cs:0,0.78) {0.056 s / 0.062 s};
    \path[fill=figSGA, draw=white, line width=1.5bp] (axis cs:0.5,0.5) rectangle (axis cs:1.5,1.5);
    \node[inner sep=0pt, font=\footnotesize, text=figSGB] at (axis cs:1,1.12) {0.87$\times$};
    \node[fig note, text=figGrey] at (axis cs:1,0.78) {0.055 s / 0.063 s};
    \path[fill=figSGA, draw=white, line width=1.5bp] (axis cs:1.5,0.5) rectangle (axis cs:2.5,1.5);
    \node[inner sep=0pt, font=\footnotesize, text=figSGB] at (axis cs:2,1.12) {0.92$\times$};
    \node[fig note, text=figGrey] at (axis cs:2,0.78) {0.059 s / 0.064 s};
    \path[fill=figSGC, draw=white, line width=1.5bp] (axis cs:-0.5,1.5) rectangle (axis cs:0.5,2.5);
    \path[fig hatch=figSGD] (axis cs:-0.5,1.5) rectangle (axis cs:0.5,2.5);
    \path[draw=white, line width=1.5bp] (axis cs:-0.5,1.5) rectangle (axis cs:0.5,2.5);
    \path[fill=figSGC, rounded corners=3pt] (axis cs:-0.42,1.6) rectangle (axis cs:0.42,2.38);
    \node[inner sep=0pt, font=\footnotesize\bfseries, text=white] at (axis cs:0,2.13) {\textgreater\ 342{\boldmath$\times$}};
    \node[fig notes=center, text=white] at (axis cs:0,1.8) {(PL 0.19 s)};
    \path[fill=figSGE, draw=white, line width=1.5bp] (axis cs:0.5,1.5) rectangle (axis cs:1.5,2.5);
    \path[fig hatch=figSGF] (axis cs:0.5,1.5) rectangle (axis cs:1.5,2.5);
    \path[draw=white, line width=1.5bp] (axis cs:0.5,1.5) rectangle (axis cs:1.5,2.5);
    \path[fill=figSGE, rounded corners=3pt] (axis cs:0.58,1.6) rectangle (axis cs:1.42,2.38);
    \node[inner sep=0pt, font=\footnotesize\bfseries, text=white] at (axis cs:1,2.13) {\textgreater\ 241{\boldmath$\times$}};
    \node[fig notes=center, text=white] at (axis cs:1,1.8) {(PL 0.26 s)};
    \path[fill=figSGG, draw=white, line width=1.5bp] (axis cs:1.5,1.5) rectangle (axis cs:2.5,2.5);
    \path[fig hatch=figSGH] (axis cs:1.5,1.5) rectangle (axis cs:2.5,2.5);
    \path[draw=white, line width=1.5bp] (axis cs:1.5,1.5) rectangle (axis cs:2.5,2.5);
    \path[fill=figSGG, rounded corners=3pt] (axis cs:1.58,1.6) rectangle (axis cs:2.42,2.38);
    \node[inner sep=0pt, font=\footnotesize\bfseries, text=white] at (axis cs:2,2.13) {\textgreater\ 137{\boldmath$\times$}};
    \node[fig notes=center, text=white] at (axis cs:2,1.8) {(PL 0.45 s)};
    \addlegendimage{fig patch={fill=figSGC}, fig handle=11.2bp, fig handle mid=5.6bp, fig textpad=1.6bp}\addlegendentry{PL faster (Drain/PL time)}
    \addlegendimage{fig patch={fill=figNoiseCell, draw=figSGI, line width=0.4bp}, fig handle=11.2bp, fig handle mid=5.6bp, fig textpad=1.6bp}\addlegendentry{Within noise (Drain s / PL s, \textless\ 0.1 s)}
    \addlegendimage{fig patch={fill=figSGC, postaction={fig hatch=figSGJ}}, fig handle=11.2bp, fig handle mid=5.6bp, fig textpad=1.6bp}\addlegendentry{Drain did not finish (ratio is a lower bound)}
  \end{axis}
  \node[anchor=south, inner sep=0pt] at ($(current bounding box.north west)!0.5!(current bounding box.north east)+(0,8pt)$) {\pgfplotslegendfromname{figLegStress}};
\end{tikzpicture}
\end{figfit}%

\caption{Drain/\tool{} time ratio on the HDFS event (\swN{} messages) for three thresholds and three
identifier-reuse rates. Hatched cells mark runs in which Drain did not finish, so the ratio is a
lower bound. Gray cells are runs below 0.1\,s, whose ratios near 1 are noise.}
\label{fig:stressgrid}
\end{figure}
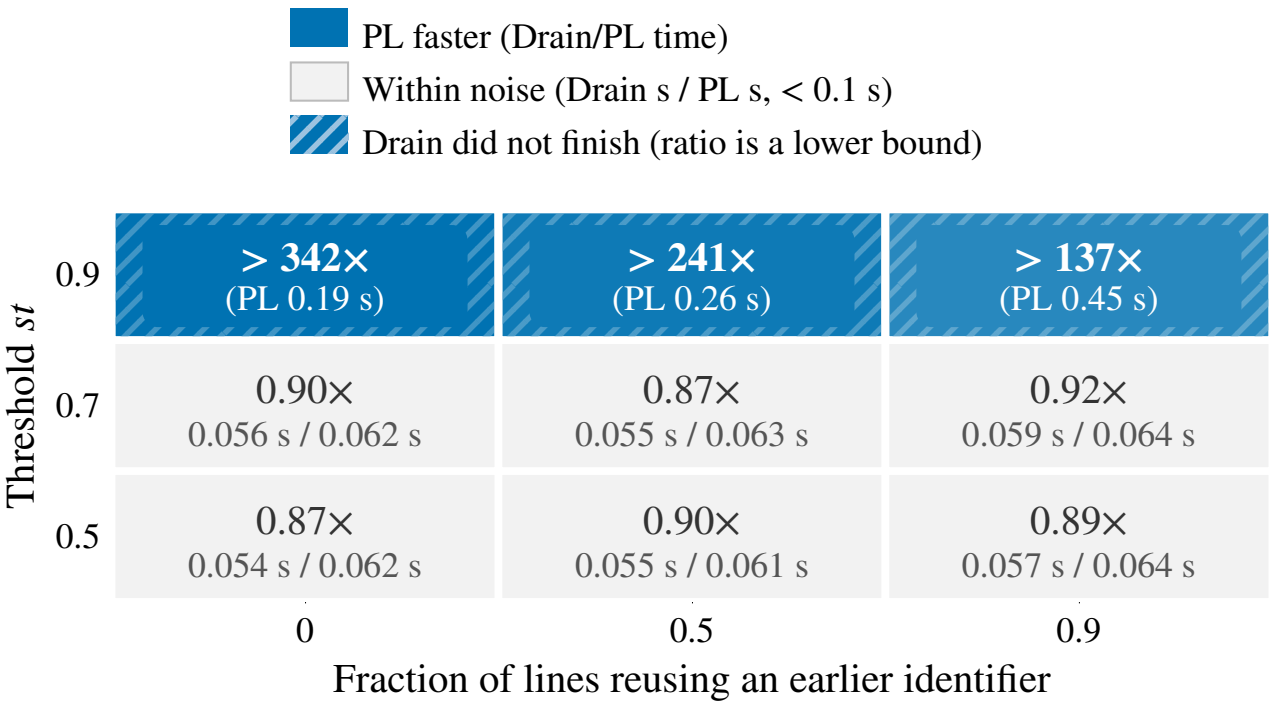

\textbf{Sensitivity to the stress setting.} We also varied the stress setting on the HDFS event above (\swN{} messages, Fig.~\ref{fig:stressgrid}), with $st\in\{0.5,0.7,0.9\}$ and a fraction of $\{0,0.5,0.9\}$ of
messages that repeat an earlier identifier. With $st\le0.7$ the identifier and the address become
\texttt{<*>} after a few messages, the leaf holds a single group, and Drain and \tool{} take the
same time (ratios \swLoMinRatio--\swLoMaxRatio{} on runs below 0.1\,s). With $st{=}0.9$ every
distinct message opens a group. Drain then processed at most \swDrainMaxLines{} lines within its budget in every setting and in all three runs (whose times differed by at most \swDrainSpreadMax\,\%), while \tool{} parsed all \swN{} in at most \swPlMaxSec\,s. The output was
identical in \swAllIdentical{} \swCount{} settings.

\begin{tcolorbox}[colback=gray!5!white,colframe=gray!75!black,sharp corners,boxrule=0.4pt]
\small\textbf{Answer to RQ4:} \tool{} returns exactly Drain's result, in theory and in \diffConfigs{} randomized
configurations (\diffMismatch{} mismatches, \diffDecisionsM\,M decisions); its two knobs change speed
only, never the output.
\end{tcolorbox}

\section{Discussion and Threats to Validity}
\label{sec:discussion}

\textbf{Exact, not better.} \tool{} reproduces Drain's grouping, including its weaknesses. HDFS still
yields the same (large) number of groups, because unmasked identifiers open singleton groups.
Better masks would shrink the leaves and help \emph{any} parser; our point is complementary. A parser should neither become
quadratic nor lose reproducibility when the masks fail. \tool{} is
therefore best read as a robustness guarantee for the Drain family rather than an accuracy result.

\textbf{Why not just write better masks?} With masks tuned per system, Drain's leaves stay small
and \tool{} gains up to \lpBestSpeedup$\times$ on only a few systems (Table~\ref{tab:time}). Tuned
masks, however, assume that every identifier of every system is known in advance. New systems,
unfamiliar log formats and logging changes after a release break this assumption, and a single
missed identifier is enough to make Drain quadratic (Table~\ref{tab:stress}). Partial failures of this
kind already occur with the published masks, which leave leaves of \lpThunderbirdLeaf{} groups on
Thunderbird and \lpOpenStackLeaf{} on OpenStack (Table~\ref{tab:time}). \tool{} reduces this
failure mode for new identifiers while costing at most \lpWorstOverheadPct\,\% in median when the masks are good, so it is a cheap
safeguard rather than a substitute for masking.

\textbf{When \tool{} does not help.} If no position of a message is rare within its leaf, or if $st$
is so small that almost every token must be selected, the selected union approaches the whole leaf and the cost
gate falls back to the plain scan. \tool{} is then no faster than Drain (and slower only by the cost of a few index lookups).
Between these extremes, when identifier values repeat, it scores only part of the leaf but still grows
quadratically (\S\ref{sec:rq3}). Known refinements of prefix and count filters, such as choosing lists by
their overlap rather than by length alone, could shrink the candidate set further without affecting
exactness; we leave them to future work. The gains appear exactly where they are needed, namely when some position, 
typically a fresh identifier, is rare in the leaf.

\textbf{Internal validity.} \tool{} shares all non-leaf-match code with the reference Drain, so a
measured difference can only come from the leaf match. Exactness is both proved (Theorem~\ref{thm:exact})
and tested on every real system and in \diffConfigs{} randomized configurations
(\diffMismatch{} mismatches). The BGL, HDFS and Spark \emph{reference} times in RQ3 are lower bounds from a
budgeted single run (Drain did not finish within 600\,s), so for those three systems exactness rests on the proof, on the
identity of the processed prefix, and on the differential tests rather than on a full line-by-line
comparison.

\textbf{External validity.} We evaluate on the \nSys{} Loghub-2.0 systems, the standard benchmark, but
they do not cover every logging style. \tool{} assumes a Drain-style grouper that (i) only appends
groups to leaves (no eviction, merge or reorder), (ii) only generalizes templates, (iii) uses
unique, increasing group ids, and (iv) scores every group of a leaf with the same similarity and
threshold. The reference Drain satisfies all four; variants that evict groups
(e.g.\ Drain3 with \texttt{max\_clusters}) violate (i) and would need the index to support deletions
and the tie-break key to encode their own ordering, a straightforward but untested extension. The extended Drain~\cite{he2018dag} violates (iv). It
divides each similarity by the number of non-\texttt{<*>} tokens of the template and checks only the
most similar group against that group's own threshold, so a group outside the candidate set can win
and turn the decision into a new group. An exact filter for it would have to bound the normalized
similarity of every group, not only its number of matches. \tool{} also keeps every group, as Drain does,
so its memory grows with the number of groups. A bounded-memory variant would need the same
deletion support. Finally, we have no production traces that show how often leaves explode after
software updates. The stress setting models this case, but its frequency in practice is not
measured.

\textbf{Measurement.} All timings are single-machine CPython in a WSL2 virtual machine, with
\lpPasses{} passes per LogPub measurement and single runs or three repeats elsewhere. Most ratios
near~1 have bootstrap intervals that contain 1 (Table~\ref{tab:time}), which is why we emphasize the
order-of-magnitude RQ3 result and the \emph{identical-output} guarantee rather than small LogPub
speedups. Absolute times would differ on other hardware; the cost analysis of \S\ref{sec:correct} predicts the
same separation between quadratic and near-linear growth on fresh identifiers, but we measured it on
one machine only.

\section{Conclusion}
\label{sec:conclusion}
Drain compares each message with every group in its leaf, an approach that remains efficient only
while leaves are small. When masks miss an identifier and too few other tokens can match, however, a
leaf can grow without bound. We presented \tool{} (Pigeonhole Leaves), a drop-in replacement for this
comparison in the reference Drain implementation that reduces this dependency for identifiers that
are new. By the pigeonhole principle, a group can qualify only if it shares one of the message's
rarest tokens, so \tool{} needs to compare the message only with the groups that do, and none may do
when the message carries a fresh identifier.

We proved that \tool{} returns exactly the reference Drain's group for every non-empty message, including Drain's
tie-breaking, and confirmed it on every line of the \nSys{} Loghub-2.0 systems under standard settings, on every
line that Drain finished in the stress runs, and in \diffConfigs{} randomized configurations. \tool{} therefore keeps Drain's accuracy unchanged (GA \meanGA, PA \meanPA, FGA
\meanFGA, FTA \meanFTA). It is at most \lpWorstOverheadPct\,\% slower than Drain in median under standard settings, is
up to \lpBestSpeedup$\times$ faster where leaves grow, and parses HDFS and Spark, which Drain does not
finish within ten minutes, in \stHDFSPgSec\,s and \stSparkPgSec\,s. On fresh identifiers it lowers the growth of
parsing time from a log-log slope of \slopeDrainRef{} to \slopeDrainPg{}; on repeating values it is faster by a
constant factor but still quadratic. Because the leaf comparison runs on every log line,
reducing its work lowers the CPU time of log processing, which may also reduce its energy use, although we did not measure energy. \tool{} changes only the leaf comparison of the reference Drain, so it can replace the leaf comparison wherever the reference Drain, with its append-only leaves,
is used, after the usual validation on the target system. Variants that evict groups, such as Drain3 with \texttt{max\_clusters}, or that score groups against
their own thresholds, such as the extended Drain~\cite{he2018dag}, are not yet supported.

Future work includes supporting Drain variants that evict groups, such as Drain3 with
\texttt{max\_clusters}, by making the index support deletions, and stronger filters for leaves where
no single token is rare.

\printcredits

\section*{Funding}
This research did not receive any
specific grant from funding agencies in the public, commercial, or not-for-profit sectors.

\section*{Declaration of competing interest}
The authors declare that they have no known competing
financial interests or personal relationships that could have appeared to influence the work
reported in this paper.

\section*{Data availability}
The Loghub-2.0 datasets analyzed in this study are publicly available~\cite{jiang2024loghub2}. The
implementation and measurement data generated during this study are not publicly available at this time
because they are part of ongoing research. The
method is described in Section~\ref{sec:method} and Algorithm~\ref{alg:pl} in sufficient detail to allow an
independent re-implementation.

\section*{Declaration of generative AI and AI-assisted technologies in the manuscript preparation process}
During the preparation of this work, the
authors used Claude Opus 5.5 (Anthropic) for text summarization, rephrasing, grammar checking, and
fixing graphs. After using this tool, the authors reviewed and edited the content as needed. We
thus declare that we, the authors, have fully authored the content of this article and take full
responsibility for the content of the publication.

\bibliographystyle{cas-model2-names}
\bibliography{references}

@inproceedings{he2017drain,
  title     = {Drain: An Online Log Parsing Approach with Fixed Depth Tree},
  author    = {Pinjia He and Jieming Zhu and Zibin Zheng and Michael R. Lyu},
  booktitle = {Proc.\ IEEE Int.\ Conf.\ Web Services (ICWS)},
  pages     = {33--40},
  year      = {2017},
  doi       = {10.1109/ICWS.2017.13}
}

@misc{he2018dag,
  title        = {A Directed Acyclic Graph Approach to Online Log Parsing},
  author       = {Pinjia He and Jieming Zhu and Pengcheng Xu and Zibin Zheng and Michael R. Lyu},
  howpublished = {arXiv preprint arXiv:1806.04356},
  year         = {2018},
  doi          = {10.48550/arXiv.1806.04356}
}

@misc{logparserdev,
  title        = {{Drainjournal.py}: prototype of the extended {Drain} in the development branch of logparser},
  author       = {{LogPAI}},
  howpublished = {\url{https://github.com/logpai/logparser/blob/dev/logparser/Drainjournal.py}},
  year         = {2018},
  note         = {Added December 2018; accessed 2026}
}

@misc{drain3,
  title        = {{Drain3}: A robust streaming log template miner},
  author       = {{LogPAI}},
  howpublished = {\url{https://github.com/logpai/Drain3}},
  year         = {2026},
  note         = {Accessed 2026}
}

@inproceedings{zhu2019benchmarks,
  title     = {Tools and Benchmarks for Automated Log Parsing},
  author    = {Jieming Zhu and Shilin He and Jinyang Liu and Pinjia He and Qi Xie and Zibin Zheng and Michael R. Lyu},
  booktitle = {Proc.\ Int.\ Conf.\ Software Engineering (ICSE)},
  pages     = {121--125},
  year      = {2019},
  doi       = {10.1109/icse-seip.2019.00021}
}

@inproceedings{jiang2024loghub2,
  title     = {A Large-Scale Evaluation for Log Parsing Techniques: How Far Are We?},
  author    = {Zhihan Jiang and Jinyang Liu and Junjie Huang and Yichen Li and Yintong Huo and Jiazhen Gu and Zhuangbin Chen and Jieming Zhu and Michael R. Lyu},
  booktitle = {Proc.\ ACM SIGSOFT Int.\ Symp.\ Software Testing and Analysis (ISSTA)},
  pages     = {223--234},
  year      = {2024},
  doi       = {10.1145/3650212.3652123}
}

@inproceedings{du2016spell,
  title     = {Spell: Streaming Parsing of System Event Logs},
  author    = {Min Du and Feifei Li},
  booktitle = {Proc.\ IEEE Int.\ Conf.\ Data Mining (ICDM)},
  pages     = {859--864},
  year      = {2016},
  doi       = {10.1109/icdm.2016.0103}
}

@article{yu2023brain,
  title   = {Brain: Log Parsing With Bidirectional Parallel Tree},
  author  = {Siyu Yu and Pinjia He and Ningjiang Chen and Yifan Wu},
  journal = {IEEE Transactions on Services Computing},
  volume  = {16},
  number  = {5},
  pages   = {3224--3237},
  year    = {2023},
  doi     = {10.1109/TSC.2023.3270566}
}

@inproceedings{gravano2001qgram,
  title     = {Approximate String Joins in a Database (Almost) for Free},
  author    = {Luis Gravano and Panagiotis G. Ipeirotis and H. V. Jagadish and Nick Koudas and S. Muthukrishnan and Divesh Srivastava},
  booktitle = {Proc.\ Int.\ Conf.\ Very Large Data Bases (VLDB)},
  pages     = {491--500},
  year      = {2001}
}

@inproceedings{chaudhuri2006primitive,
  title     = {A Primitive Operator for Similarity Joins in Data Cleaning},
  author    = {Surajit Chaudhuri and Venkatesh Ganti and Raghav Kaushik},
  booktitle = {Proc.\ IEEE Int.\ Conf.\ Data Engineering (ICDE)},
  pages     = {5},
  year      = {2006},
  doi       = {10.1109/icde.2006.9}
}

@inproceedings{bayardo2007allpairs,
  title     = {Scaling Up All Pairs Similarity Search},
  author    = {Roberto J. Bayardo and Yiming Ma and Ramakrishnan Srikant},
  booktitle = {Proc.\ Int.\ World Wide Web Conf.\ (WWW)},
  pages     = {131--140},
  year      = {2007},
  doi       = {10.1145/1242572.1242591}
}

@inproceedings{xiao2008ppjoin,
  title     = {Efficient Similarity Joins for Near Duplicate Detection},
  author    = {Chuan Xiao and Wei Wang and Xuemin Lin and Jeffrey Xu Yu},
  booktitle = {Proc.\ Int.\ World Wide Web Conf.\ (WWW)},
  pages     = {131--140},
  year      = {2008},
  doi       = {10.1145/1367497.1367516}
}

@inproceedings{manku2007simhash,
  title     = {Detecting Near-Duplicates for Web Crawling},
  author    = {Gurmeet Singh Manku and Arvind Jain and Anish Das Sarma},
  booktitle = {Proc.\ Int.\ World Wide Web Conf.\ (WWW)},
  pages     = {141--150},
  year      = {2007},
  doi       = {10.1145/1242572.1242592}
}

@inproceedings{sarawagi2004setjoins,
  title     = {Efficient Set Joins on Similarity Predicates},
  author    = {Sunita Sarawagi and Alok Kirpal},
  booktitle = {Proc.\ ACM SIGMOD Int.\ Conf.\ Management of Data},
  pages     = {743--754},
  year      = {2004},
  doi       = {10.1145/1007568.1007652}
}

@inproceedings{li2008merging,
  title     = {Efficient Merging and Filtering Algorithms for Approximate String Searches},
  author    = {Chen Li and Jiaheng Lu and Yiming Lu},
  booktitle = {Proc.\ IEEE Int.\ Conf.\ Data Engineering (ICDE)},
  pages     = {257--266},
  year      = {2008},
  doi       = {10.1109/ICDE.2008.4497434}
}

@article{norouzi2014mih,
  title   = {Fast Exact Search in {Hamming} Space With Multi-Index Hashing},
  author  = {Mohammad Norouzi and Ali Punjani and David J. Fleet},
  journal = {IEEE Transactions on Pattern Analysis and Machine Intelligence},
  volume  = {36},
  number  = {6},
  pages   = {1107--1119},
  year    = {2014},
  doi     = {10.1109/TPAMI.2013.231}
}

@article{qin2018pigeonring,
  title   = {Pigeonring: A Principle for Faster Thresholded Similarity Search},
  author  = {Jianbin Qin and Chuan Xiao},
  journal = {Proceedings of the VLDB Endowment},
  volume  = {12},
  number  = {1},
  pages   = {28--42},
  year    = {2018},
  doi     = {10.14778/3275536.3275539}
}

@misc{shan2026celerlog,
  title        = {{CelerLog}: Fast Log Parsing via Dynamic Routing},
  author       = {Shan, Shiwen and Huo, Yintong and Wang, Minxing and Wu, Zhiying and Su, Yuxin and Zheng, Zibin},
  howpublished = {arXiv preprint arXiv:2605.26005},
  year         = {2026}
}

@inproceedings{varparser2026,
  title     = {{VarParser}: Unleashing the Neglected Power of Variables for {LLM}-based Log Parsing},
  author    = {Jinrui Sun and Tong Jia and Minghua He and Ying Li},
  booktitle = {Proc.\ ACM Web Conference (WWW)},
  pages     = {6965--6976},
  year      = {2026},
  doi       = {10.1145/3774904.3792095}
}

@article{small2026beautiful,
  title   = {Small is Beautiful: A Practical and Efficient Log Parsing Framework},
  author  = {Minxing Wang and Yintong Huo},
  journal = {Proc.\ ACM on Software Engineering (FSE)},
  volume  = {3},
  number  = {FSE},
  pages   = {390--410},
  year    = {2026},
  doi     = {10.1145/3797145}
}

@inproceedings{jiang2008abstracting,
  title     = {Abstracting Execution Logs to Execution Events for Enterprise Applications},
  author    = {Zhen Ming Jiang and Ahmed E. Hassan and Parminder Flora and Gilbert Hamann},
  booktitle = {Proc.\ Int.\ Conf.\ Quality Software (QSIC)},
  year      = {2008},
  doi       = {10.1109/QSIC.2008.50},
  pages     = {181--186}
}

@inproceedings{jiang2024lilac,
  title     = {{LILAC}: Log Parsing using {LLM}s with Adaptive Parsing Cache},
  author    = {Jiang, Zhihan and Liu, Jinyang and Chen, Zhuangbin and Li, Yichen and Huang, Junjie and Huo, Yintong and He, Pinjia and Gu, Jiazhen and Lyu, Michael R.},
  booktitle = {Proc.\ ACM Int.\ Conf.\ Foundations of Software Engineering (FSE)},
  year      = {2024},
  pages     = {137--160},
  doi       = {10.1145/3643733}
}

@inproceedings{xiao2024free,
  title     = {Demonstration-Free: Towards More Practical Log Parsing with Large Language Models},
  author    = {Yi Xiao and Van-Hoang Le and Hongyu Zhang},
  booktitle = {Proc.\ IEEE/ACM Int.\ Conf.\ Automated Software Engineering (ASE)},
  pages     = {153--165},
  year      = {2024},
  doi       = {10.1145/3691620.3694994}
}

@article{huang2025no,
  title     = {No More Labelled Examples? {An} Unsupervised Log Parser with {LLMs}},
  author    = {Junjie Huang and Zhihan Jiang and Zhuangbin Chen and Michael R. Lyu},
  journal   = {Proceedings of the ACM on Software Engineering},
  volume    = {2},
  number    = {FSE},
  pages     = {2406--2429},
  year      = {2025},
  doi       = {10.1145/3729377}
}

@inproceedings{nedelkoski2020nulog,
  title     = {Self-Supervised Log Parsing},
  author    = {Sasho Nedelkoski and Jasmin Bogatinovski and Alexander Acker and Jorge Cardoso and Odej Kao},
  booktitle = {Machine Learning and Knowledge Discovery in Databases: Applied Data Science Track (ECML PKDD 2020)},
  series    = {LNCS},
  pages     = {122--138},
  year      = {2021},
  doi       = {10.1007/978-3-030-67667-4_8}
}

@inproceedings{liu2022uniparser,
  title     = {UniParser: A Unified Log Parser for Heterogeneous Log Data},
  author    = {Yudong Liu and Xu Zhang and Shilin He and Hongyu Zhang and Liqun Li and Yu Kang and Yong Xu and Minghua Ma and Qingwei Lin and Yingnong Dang and Saravan Rajmohan and Dongmei Zhang},
  booktitle = {Proc.\ TheWebConf (WWW)},
  pages     = {1893--1901},
  year      = {2022},
  doi       = {10.1145/3485447.3511993}
}

@inproceedings{huo2023semparser,
  title     = {{SemParser}: A Semantic Parser for Log Analytics},
  author    = {Yintong Huo and Yuxin Su and Cheryl Lee and Michael R. Lyu},
  booktitle = {Proc.\ ICSE},
  pages     = {881--893},
  year      = {2023},
  doi       = {10.1109/icse48619.2023.00082}
}

@inproceedings{le2023logppt,
  title     = {Log Parsing with Prompt-based Few-shot Learning},
  author    = {Van-Hoang Le and Hongyu Zhang},
  booktitle = {Proc.\ IEEE/ACM Int.\ Conf.\ Software Engineering (ICSE)},
  year      = {2023},
  pages     = {2438--2449},
  doi       = {10.1109/icse48619.2023.00204}
}

@inproceedings{liu2023logprompt,
  title     = {Interpretable Online Log Analysis Using Large Language Models with Prompt Strategies},
  author    = {Yilun Liu and Shimin Tao and Weibin Meng and Jingyu Wang and Wenbing Ma and Yuhang Chen and Yanqing Zhao and Hao Yang and Yanfei Jiang and Xun Chen},
  booktitle = {Proc.\ IEEE/ACM Int.\ Conf.\ Program Comprehension (ICPC)},
  pages     = {35--46},
  year      = {2024},
  doi       = {10.1145/3643916.3644408}
}

@inproceedings{xu2024divlog,
  title     = {{DivLog}: Log Parsing with Prompt Enhanced In-Context Learning},
  author    = {Junjielong Xu and Ruichun Yang and Yintong Huo and Chengyu Zhang and Pinjia He},
  booktitle = {Proc.\ ICSE},
  pages     = {1--12},
  year      = {2024},
  doi       = {10.1145/3597503.3639155}
}

@inproceedings{vaarandi2003slct,
  title     = {A Data Clustering Algorithm for Mining Patterns from Event Logs},
  author    = {Risto Vaarandi},
  booktitle = {Proc.\ IEEE Workshop on IP Operations and Management (IPOM)},
  pages     = {119--126},
  year      = {2003},
  doi       = {10.1109/ipom.2003.1251233}
}

@inproceedings{vaarandi2015logcluster,
  title     = {{LogCluster}: A Data Clustering and Pattern Mining Algorithm for Event Logs},
  author    = {Risto Vaarandi and Mauno Pihelgas},
  booktitle = {Proc.\ Int.\ Conf.\ Network and Service Management (CNSM)},
  pages     = {1--7},
  year      = {2015},
  doi       = {10.1109/cnsm.2015.7367331}
}

@inproceedings{fu2009lke,
  title     = {Execution Anomaly Detection in Distributed Systems through Unstructured Log Analysis},
  author    = {Qiang Fu and Jian-Guang Lou and Yi Wang and Jiang Li},
  booktitle = {Proc.\ IEEE Int.\ Conf.\ Data Mining (ICDM)},
  pages     = {149--158},
  year      = {2009},
  doi       = {10.1109/icdm.2009.60}
}

@inproceedings{hamooni2016logmine,
  title     = {{LogMine}: Fast Pattern Recognition for Log Analytics},
  author    = {Hossein Hamooni and Biplob Debnath and Jianwu Xu and Hui Zhang and Guofei Jiang and Abdullah Mueen},
  booktitle = {Proc.\ ACM Int.\ Conf.\ Information and Knowledge Management (CIKM)},
  pages     = {1573--1582},
  year      = {2016},
  doi       = {10.1145/2983323.2983358}
}

@inproceedings{makanju2009iplom,
  title     = {Clustering Event Logs Using Iterative Partitioning},
  author    = {Adetokunbo Makanju and A. Nur Zincir-Heywood and Evangelos E. Milios},
  booktitle = {Proc.\ ACM SIGKDD Int.\ Conf.\ Knowledge Discovery and Data Mining (KDD)},
  pages     = {1255--1264},
  year      = {2009},
  doi       = {10.1145/1557019.1557154}
}

@inproceedings{du2017deeplog,
  title     = {{DeepLog}: Anomaly Detection and Diagnosis from System Logs through Deep Learning},
  author    = {Min Du and Feifei Li and Guineng Zheng and Vivek Srikumar},
  booktitle = {Proc.\ ACM SIGSAC Conf.\ Computer and Communications Security (CCS)},
  pages     = {1285--1298},
  year      = {2017},
  doi       = {10.1145/3133956.3134015}
}

@inproceedings{zhang2019robust,
  title     = {Robust Log-based Anomaly Detection on Unstable Log Data},
  author    = {Xu Zhang and Yong Xu and Qingwei Lin and Bo Qiao and Hongyu Zhang and Yingnong Dang and Chunyu Xie and Xinsheng Yang and Qian Cheng and Ze Li and others},
  booktitle = {Proc.\ ACM Joint Meeting on European Software Engineering Conf.\ and Symp.\ Foundations of Software Engineering (ESEC/FSE)},
  pages     = {807--817},
  year      = {2019},
  doi       = {10.1145/3338906.3338931}
}

@inproceedings{he2016experience,
  title     = {Experience Report: System Log Analysis for Anomaly Detection},
  author    = {Shilin He and Jieming Zhu and Pinjia He and Michael R. Lyu},
  booktitle = {Proc.\ IEEE Int.\ Symp.\ Software Reliability Engineering (ISSRE)},
  pages     = {207--218},
  year      = {2016},
  doi       = {10.1109/issre.2016.21}
}

@inproceedings{amar2019mining,
  title     = {Mining Historical Test Logs to Predict Bugs and Localize Faults in the Test Logs},
  author    = {Anunay Amar and Peter C. Rigby},
  booktitle = {Proc.\ IEEE/ACM Int.\ Conf.\ Software Engineering (ICSE)},
  pages     = {140--151},
  year      = {2019},
  doi       = {10.1109/icse.2019.00031}
}

@inproceedings{he2018identifying,
  title     = {Identifying Impactful Service System Problems via Log Analysis},
  author    = {Shilin He and Qingwei Lin and Jian-Guang Lou and Hongyu Zhang and Michael R. Lyu and Dongmei Zhang},
  booktitle = {Proc.\ ACM Joint Meeting on European Software Engineering Conf.\ and Symp.\ Foundations of Software Engineering (ESEC/FSE)},
  pages     = {60--70},
  year      = {2018},
  doi       = {10.1145/3236024.3236083}
}

@inproceedings{xu2009largescale,
  title     = {Detecting Large-Scale System Problems by Mining Console Logs},
  author    = {Wei Xu and Ling Huang and Armando Fox and David Patterson and Michael I. Jordan},
  booktitle = {Proc.\ ACM Symp.\ Operating Systems Principles (SOSP)},
  pages     = {117--132},
  year      = {2009},
  doi       = {10.1145/1629575.1629587}
}

@article{he2021survey,
  title   = {A Survey on Automated Log Analysis for Reliability Engineering},
  author  = {Shilin He and Pinjia He and Zhuangbin Chen and Tianyi Yang and Yuxin Su and Michael R. Lyu},
  journal = {ACM Computing Surveys},
  volume  = {54},
  number  = {6},
  pages   = {1--37},
  year    = {2021},
  doi       = {10.1145/3460345}
}

@misc{dong2024agentops,
  title        = {{AgentOps}: Enabling Observability of {LLM} Agents},
  author       = {Liming Dong and Qinghua Lu and Liming Zhu},
  howpublished = {arXiv preprint arXiv:2411.05285},
  year         = {2024}
}

@misc{axiomdrain3,
  title        = {{drain3} (Go): a streaming Drain log template miner with an anchor-token match prefilter},
  author       = {{Axiom}},
  howpublished = {\url{https://github.com/axiomhq/drain3}},
  year         = {2026},
  note         = {Accessed 2026; see the \texttt{prefilterBucket} first/last-anchor index in \texttt{drain.go}}
}

@inproceedings{huang2025loglshd,
  title     = {{LogLSHD}: Fast Log Parsing with Locality-Sensitive Hashing and Dynamic Time Warping},
  author    = {Shu-Wei Huang and Xingfang Wu and Heng Li},
  booktitle = {Proc. 21st Int. Conf. Predictive Models and Data Analytics in Software Engineering (PROMISE)},
  pages     = {11--20},
  year      = {2025},
  doi       = {10.1145/3727582.3728685}
}

@inproceedings{li2025bytebrain,
  title     = {Adaptive and Efficient Log Parsing as a Cloud Service},
  author    = {Zeyan Li and Jie Song and Tieying Zhang and Tao Yang and Xiongjun Ou and Yingjie Ye and Pengfei Duan and Muchen Lin and Jianjun Chen},
  booktitle = {Companion of the 2025 Int. Conf. Management of Data (SIGMOD Companion)},
  pages     = {512--524},
  year      = {2025},
  doi       = {10.1145/3722212.3724427}
}

\end{document}